\documentclass{article}
\usepackage{color, xcolor, colortbl}
\usepackage{booktabs,tabularx}
\usepackage{graphicx,epstopdf}
\usepackage{geometry}
\usepackage{enumerate}
\usepackage{amsmath,amssymb,amsthm}
\usepackage{algorithm}
\usepackage{algorithmic}
\usepackage{caption}
\usepackage{array}
\usepackage{bm}
\usepackage{appendix}
\usepackage{multirow}
\usepackage{braket}
\usepackage[english]{babel}
\usepackage{aliascnt}
\usepackage{hyperref}
\usepackage[capitalize]{cleveref}
\usepackage[sort&compress,square,numbers]{natbib}
\usepackage{adjustbox}
\usepackage{xspace}
\usepackage[roman]{complexity}
\usepackage{soul}
\usepackage{tikz}
\usepackage{rotating}
\usepackage{setspace}
\usepackage{fancyhdr}
\usepackage{float}
\usepackage{placeins}
\usepackage{subfig}
\makeatletter
\renewcommand{\paragraph}{\@startsection{paragraph}{4}{\z@}%
    {.8ex \@plus .3ex \@minus .2ex}%
    {-1em}%
    {\normalfont\normalsize\bfseries}}
\makeatother

\DeclareMathOperator{\sinc}{sinc}

\usepackage{authblk}

\newcommand{\norm}[1]{\left\lVert#1\right\rVert}

\newcommand{\dd}{\,\mathrm{d}}
\newcommand{\Or}{\mathcal{O}}

\theoremstyle{plain}

\newtheorem{thm}{\protect\theoremname}

\crefname{thm}{Theorem}{Theorems}
\Crefname{thm}{Theorem}{Theorems}

\newaliascnt{lemma}{thm}
\newtheorem{lemma}[lemma]{\protect\lemmaname}
\aliascntresetthe{lemma}

\newaliascnt{prop}{thm}

\aliascntresetthe{prop}

\newaliascnt{cor}{thm}

\aliascntresetthe{cor}

\newaliascnt{rem}{thm}

\aliascntresetthe{rem}

\newaliascnt{assumption}{thm}

\aliascntresetthe{assumption}

\newaliascnt{defn}{thm}

\aliascntresetthe{defn}

\newaliascnt{notation}{thm}

\aliascntresetthe{notation}

\newaliascnt{fact}{thm}

\aliascntresetthe{fact}

\providecommand{\definitionname}{Definition}
\providecommand{\assumptionname}{Assumption}
\providecommand{\corollaryname}{Corollary}
\providecommand{\lemmaname}{Lemma}
\providecommand{\propositionname}{Proposition}
\providecommand{\remarkname}{Remark}
\providecommand{\theoremname}{Theorem}

\colorlet{ink}{black!80!blue}
\colorlet{slate}{black!62!blue!70!gray}
\colorlet{rulegray}{gray!38!white}
\colorlet{column}{teal!80!black}
\colorlet{columnbg}{teal!9!white}
\colorlet{row}{blue!58!black}
\colorlet{rowbg}{blue!6!white}
\colorlet{swapcolor}{orange!70!black}
\colorlet{swapbg}{orange!12!white}
\colorlet{lcubg}{gray!10!white}

\newcommand{\fsize}[1]{\fontsize{#1bp}{\dimexpr#1bp+3bp\relax}\selectfont}
\newcommand{\readout}[3]{\fill[#3] (#1,#2) circle[radius=3.6bp];}
\newcommand{\zeroctrl}[3]{\draw[draw=#3,fill=white,line width=1.5bp] (#1,#2) circle[radius=4.1bp];}
\newcommand{\crosswire}[3]{%
  \draw[#3,line width=2.1bp] (#1-5,#2-5)--(#1+5,#2+5) (#1-5,#2+5)--(#1+5,#2-5);}
\newcommand{\gate}[5]{\node[gate,draw=#3,fill=#4,text=#3] at (#1,#2) {$#5$};}
\newcommand{\linkgate}[4]{\draw[#4,line width=1.4bp] (#1,#2)--(#1,#3);}
\newcommand{\capgate}[3]{\node[align=center,font=\sffamily\fsize{13},text=#2] at (#1,368) {#3};}
\newcommand{\entryoracle}[5]{%
  \linkgate{#1}{411}{528}{#2}
  \foreach \yy in {411,450,489}{\readout{#1}{\yy}{#2}}
  \gate{#1}{528}{#2}{#3}{O_{#4}#5}}
\newcommand{\slotxor}[5]{%
  \linkgate{#1}{411}{#4}{#2}
  \readout{#1}{411}{#2}\readout{#1}{450}{#2}
  \zeroctrl{#1}{#4}{#2}
  \gate{#1}{489}{#2}{#3}{\oplus d_{#5}}}
\newcommand{\candidate}[4]{%
  \linkgate{#1}{411}{489}{#2}
  \readout{#1}{411}{#2}\readout{#1}{489}{#2}
  \gate{#1}{450}{#2}{#3}{\oplus #4}}

\title{Quantum simulation of chemistry with polylogarithmic scaling in basis size}
 \author[1,2]{Di Fang}

 \affil[1]{Department of Mathematics, Duke University}
 \affil[2]{Duke Quantum Center, Duke University}

\date{}

\begin{document}
\maketitle

\begin{abstract}

Nonrelativistic quantum chemistry is governed by many-body systems with Coulomb interactions. In first quantization, the Coulomb singularity causes the gate counts of prior state-of-the-art circuits for both dynamics and ground-state energy estimation to scale at least polynomially with the number $M$ of one-particle basis functions, as does the operator norm of the Coulomb interaction. Despite the difficulties, can we nevertheless achieve a polylogarithmic dependence on $M$ in the gate count? In this work, we construct a first-quantized interaction-picture circuit for Hamiltonian simulation whose gate count scales only as $\operatorname{polylog}(M)$, an exponential improvement over the $\widetilde{O}(M^{1/3})$ scaling of prior state-of-the-art algorithms. This improvement in basis-size dependence carries over directly to ground-state energy estimation. The key idea is to directly block-encode the time integral of the interaction-picture Hamiltonian instead of the instantaneous Hamiltonian itself. Our circuit exploits destructive interference inspired by continuum structure. Including spatial discretization errors, we obtain gate complexities that scale polylogarithmically with inverse precision for dynamics and nearly linearly for ground-state energy estimation, improving upon all prior end-to-end complexity bounds for both tasks.

\end{abstract}

\section{Introduction}

Quantum chemistry has long been regarded as one of the most promising applications of quantum computing. At its heart lies the quantum many-body problem with Coulomb interactions. Two central computational tasks are simulating the dynamics of electrons and nuclei and estimating the electronic ground-state energy of molecules. Hamiltonian simulation is fundamental to both, as time evolution is itself of physical interest in chemical dynamics and serves as a key subroutine for ground-state energy estimation
 via quantum phase estimation.

Substantial advances have been made in quantum circuit constructions in both first quantization~\cite{Wiesner1996,AbramsLloyd1997,Zalka1998,KassalJordanLoveMohseniAspuru-Guzik2008,TolouiLove2013,KivlichanWiebeBabbushEtAl2017,BabbushBerrySandersKivlichanSchererWeiLoveAspuru-Guzik2017,BerryKieferovaSchererEtAl2018,BabbushBerryMcCleanNeven2019,SuBerryWiebeRubinBabbush2021,ChildsLengEtAl2022,BabbushHugginsBerryUngZhaoEtAlBaczewskiLee2023,GeorgesBotheSunderhaufEtAl2025,HugginsLeimkuhlerStetinaWhaley2025,BerryWanBaczewskiEklundTikkuEtAl2026,EklundTikkuSinnottHugginsLowEtAl2026,DutkiewiczWhiteLowDePrinceHarriganEtAl2026} and second quantization~\cite{AspuruGuzikDutoiLoveHead-Gordon2005,BabbushBerryDominicKivlichanWeiLoveAspuru-Guzik2016,BabbushWiebeMcCleanMcClainNevenChan2018,KivlichanMcCleanWiebeGidneyAspuru-GuzikChanBabbush2018,BabbushGidneyBerryWiebeEtAl2018,BerryGidneyMottaMcCleanBabbush2019,MottaYeMcCleanLiEtAl2021,LeeBerryGidneyHugginsMcCleanEtAl2021,LowKingBerryHanDePrinceEtAl2025,LiuZhuLowLinYang2025}. These developments have been accompanied by detailed resource estimates for a wide range of applications in quantum chemistry and materials science~\cite{McCleanBabbushLoveAspuru-Guzik2014,ReiherWiebeSvoreWeckerTroyer2017,KivlichanGidneyBerryWiebeEtAl2020,VonBurgLowHaenerSteigerReiherEtAl2021,DelgadoCasaresDosReisShokrianZiniCamposEtAl2022,ShokrianZiniDelgadoDosReisMorenoCasaresMuellerEtAl2023,BabbushHugginsBerryUngZhaoEtAlBaczewskiLee2023,BerryRubinElnabawyEtAl2024,RubinBerryKononovEtAlLeeNevenBabbushBaczewski2024,DaJornadaLostaglioPallisterSahinogluSeetharam2025,PocrnicLoaizaArrazolaWiebeMotlagh2026,DutkiewiczWhiteLowDePrinceHarriganEtAl2026,PathakKononovBaczewski2026}.

One particularly appealing feature of first quantization is that representing a particle in a basis of size $M$ requires only $\Or(\log M)$ qubits.
Achieving a similarly favorable dependence in the \textit{gate complexity}, however, is much more challenging. A major breakthrough came with the seminal work on first-quantized plane-wave quantum simulation~\cite{BabbushBerryMcCleanNeven2019,SuBerryWiebeRubinBabbush2021}, which achieved gate counts \textit{sublinear} in the basis size. More recently, sum-of-squares spectral amplification~\cite{DutkiewiczWhiteLowDePrinceHarriganEtAl2026} further improved the basis-size dependence of qubitization-based ground-state energy estimation from $\widetilde{\Or}(M^{2/3})$ to $\widetilde{\Or}(M^{1/2})$ at fixed volume. Despite these remarkable advances, the gate counts for Hamiltonian simulation in existing first-quantized plane-wave algorithms still grow polynomially with $M$.~\footnote{For smooth, bounded potentials, a polylogarithmic dependence on the basis size is already achievable in the interaction picture, e.g.,~\cite{LowWiebe2019,AnFangLin2021,an2022time,ChildsLengEtAl2022,FangLiuSarkar2025,BornsweilFangZhang2025,FangLiuZhu2025,FangZhang2025,FangOrellanaMateo2026}, as the potential norm remains uniformly bounded under spatial refinement.}

Recent progress on the end-to-end simulation of chemical dynamics~\cite{EklundTikkuSinnottHugginsLowEtAl2026} highlights both this challenge and its practical significance. With an exponentially faster algorithm for initial-state preparation, time evolution remains the only step in estimating reaction yields whose gate complexity grows polynomially with the basis size.

A key obstacle to overcoming this bottleneck is the Coulomb singularity, leading to the unboundedness of the potential. In first quantization, the operator norm of the discretized Coulomb potential grows linearly with the momentum cutoff, and hence as $M^{1/3}$ at fixed volume~\cite{BabbushBerryMcCleanNeven2019,SuBerryWiebeRubinBabbush2021}. Any block encoding of the potential therefore requires a subnormalization factor of at least this order. Even in the interaction picture, where the kinetic term is transformed away, any block encoding of the \textit{instantaneous} Hamiltonian still requires such a subnormalization factor.

This raises a fundamental question:
\begin{center}
\textit{Can we achieve a polylogarithmic dependence on the basis size in the number of gates for Hamiltonian simulation, despite the Coulomb singularity?}
\end{center}

In this work, we answer this question affirmatively for many-body Coulomb systems. Our key idea is to directly block-encode the \textit{time integral} of the interaction-picture Hamiltonian over a short time interval, instead of the instantaneous Hamiltonian itself. Building on the first-quantized interaction-picture framework, we construct a new quantum circuit that reduces the gate dependence on the number $M$ of one-particle plane waves from $\widetilde{\Or}(M^{1/3})$ in prior state-of-the-art interaction-picture algorithms~\cite{BabbushBerryMcCleanNeven2019,SuBerryWiebeRubinBabbush2021} to $\Or(\polylog(M))$ at fixed volume. This gives an \textit{exponential improvement in the basis-size dependence of time evolution}. Our algorithm applies to both electronic dynamics with fixed nuclei and fully coupled electron-nuclear dynamics.

The improvement in Hamiltonian simulation directly translates into an improved gate complexity for ground-state energy estimation, where time evolution serves as a fundamental subroutine. We summarize the improvements in basis-size dependence for both tasks in \cref{tab:basis-dependence-fixed}. Our main results with full parameter dependence are given in \cref{tab:main-gate-counts}, with a comparison of end-to-end gate complexities provided in \cref{tab:all-compare} in \cref{sec:app_end_to_end_compare}.
\begin{table}[htbp]
\centering
\small
\setlength{\tabcolsep}{5pt}
\begin{tabular}{@{}lcc@{}}
\hline\hline
Algorithm & Hamiltonian simulation & Ground-state energy estimation \\
\hline
Qubitization~\cite{LowChuang2019,SuBerryWiebeRubinBabbush2021}
& $\widetilde{\Or}(TM^{2/3}\polylog(1/\epsilon))$
& $\widetilde{\Or}(M^{2/3}/\epsilon)$ \\[4pt]
SOS spectral amplification~\cite{DutkiewiczWhiteLowDePrinceHarriganEtAl2026}
& ---
& $\widetilde{\Or}(M^{1/2}/\epsilon)$ \\[4pt]
Interaction picture~\cite{BabbushBerryMcCleanNeven2019,SuBerryWiebeRubinBabbush2021}
& $\widetilde{\Or}(TM^{1/3}\polylog(1/\epsilon))$
& $\widetilde{\Or}(M^{1/3}/\epsilon)$ \\[4pt]
\textbf{This work}
& {\boldmath $\Or(T\operatorname{polylog}(MT/\epsilon))$}
& {\boldmath $\Or(\epsilon^{-1}\operatorname{polylog}(M/\epsilon))$} \\
\hline\hline
\end{tabular}
\caption{Gate complexity of first-quantized algorithms for Hamiltonian simulation and ground-state energy estimation at fixed particle number and volume. Here $M$ denotes the number of one-particle plane waves, $T$ is the evolution time, and $\epsilon$ is the target accuracy for each task. Both tasks assume a prepared input state. For ground-state energy estimation, we assume constant ground-state overlap and require constant success probability. A dash indicates that the corresponding bound for general time evolution is not established in the cited work.}
\label{tab:basis-dependence-fixed}
\end{table}

For chemical dynamics, combining our circuit with the recent advances in initial-state preparation and measurement~\cite{EklundTikkuSinnottHugginsLowEtAl2026} would yield a polylogarithmic dependence on the basis size throughout the entire quantum computation, from initial-state preparation through time evolution to the measurement of reaction yields.

The significance of this improvement becomes particularly apparent when we return to the original continuum problem. Due to the Coulomb singularity, the spatial discretization error typically decays only algebraically with the basis size. Consequently, even a sublinear dependence on the basis size can translate into a polynomial dependence on the inverse target precision. With a polylogarithmic dependence on the basis size, however, \textit{algebraic convergence in space suffices to achieve polylogarithmic gate complexity in the inverse precision for time evolution}. Combining our circuit construction with recent spatial discretization error analyses~\cite{FangZhang2026,BerryTikkuSimonBabbush2026}, we obtain end-to-end gate counts of $\polylog(1/\epsilon)$ for dynamics and $\widetilde{\Or}(1/\epsilon)$ for ground-state energy estimation, with all spatial errors explicitly controlled under the corresponding assumptions.

Perhaps surprisingly, the key to overcoming the computational challenge posed by the Coulomb singularity comes from the continuum dynamics itself. Let $H=A+B$, where $A$ is the kinetic energy and $B$ is the Coulomb potential. Although the interaction-picture Hamiltonian $H_I(s)=e^{isA}Be^{-isA}$ is unbounded at every instant, its time integral
\begin{equation}\label{eq:integral_H_I}
    \int_0^h H_I(s)\,\dd s
    =
    \int_0^h e^{isA}Be^{-isA}\,\dd s
\end{equation}
defines a bounded operator on $L_x^2$ for every $h>0$. This is a consequence of the intrinsic Kato supersmoothing structure of Coulomb dynamics~\cite{KatoYajima1989,BezSugimoto2017}. Physically, free propagation limits how long a wave packet can remain concentrated near a particle collision. This continuum observation motivates us to directly block-encode the \textit{entire time integral} in \cref{eq:integral_H_I} after spatial discretization. By exploiting the cancellation of rapidly oscillating phases in the plane-wave basis, we construct a block encoding of the resulting operator $I_h$ with a subnormalization factor that grows only logarithmically with the basis size.

The same physical insight has recently guided the design of a randomized product formula, supersmoothing qDRIFT~\cite{FangYoon2026}. Here, it guides the construction of an efficient quantum circuit in the interaction picture. Together, these results suggest that the intrinsic structure of continuum dynamics can serve as an \textit{algorithmic resource}. We envision broader applications of this continuum-inspired approach to quantum algorithm design.

\subsection{Problem setup}

We consider a many-body Coulomb system with $\eta$ electrons and $N_{\mathrm{nuc}}$ nuclei. When both the electrons and the nuclei are treated quantum mechanically, the Hamiltonian in atomic units is
\begin{equation}\label{eq:coulomb-full}
    H=A+B=-\sum_{i=1}^{N}\frac{1}{2\mu_i}\Delta_{x_i}
    +\sum_{1\leq i<j\leq N}\frac{c_{ij}}{|x_i-x_j|},
    \quad N=\eta+N_{\mathrm{nuc}},
\end{equation}
where $\mu_i$ is the mass of particle $i$ and $c_{ij}$ is the product of the two charges. We assume that the nuclear charges are positive integers with total charge $\Or(\eta)$, as for neutral atoms and molecules. For moving nuclei, we assume that their masses are bounded above and away from zero. For fixed nuclei, we omit the nuclear kinetic energy and treat the nuclear positions as parameters. We account for the nuclear repulsion separately as a known constant. Our goal is to approximate the full wave function $e^{-iTH}\psi_0$ to accuracy $\epsilon$ in the $L^2$ norm. For fixed nuclei, we also consider ground-state energy estimation to additive error $\epsilon$.

Our approach builds on a series of seminal contributions to the first-quantized quantum simulation of chemistry~\cite{KassalJordanLoveMohseniAspuru-Guzik2008,KivlichanWiebeBabbushEtAl2017,BabbushBerryMcCleanNeven2019,SuBerryWiebeRubinBabbush2021}. In particular, we adopt the plane-wave interaction-picture framework developed in~\cite{BabbushBerryMcCleanNeven2019,SuBerryWiebeRubinBabbush2021}.

Here we use a first-quantized plane-wave basis with $M=(2m+1)^3$ plane waves per quantum particle in a periodic box of side length $\ell\geq1$. We use the mean-zero periodic Coulomb potential and denote the resulting Galerkin Hamiltonian by $H_M=A_M+B_M$. We take the physical parameters as known classical inputs and assume a prepared input state.

\subsection{Main results}

Our main contribution is a new circuit for Hamiltonian simulation in the interaction picture. The key is to exploit the cancellation of rapidly oscillating phases by integrating the matrix elements of the interaction-picture Hamiltonian in time \textit{before} constructing the block encoding. For the electron-electron interaction, our circuit block-encodes the first Dyson integral $I_h$. For every $h>0$, the subnormalization factor $\alpha_h$ satisfies
\begin{equation}\label{eq:main-integral}
    I_h=\int_0^h e^{isA_M}B_Me^{-isA_M}\dd s,
    \quad
    \alpha_h=\Or\!\left(\eta^2\left(\sqrt h+\frac{h}{\ell}\log(2M)\right)\right).
\end{equation}
Thus the subnormalization factor depends \ul{only logarithmically on the basis size}. We summarize the key ideas behind this block encoding in \cref{sec:main-ideas}. In \cref{sec:circuit}, we give the circuit construction and show that implementing the normalized block $I_h/\alpha_h$ to accuracy $\delta$ in operator norm requires $\Or(\eta\,\operatorname{polylog}(\eta M/\delta))$ gates.

A further challenge is to retain this favorable basis-size dependence in the higher-order terms of the interaction-picture Dyson expansion~\cite{LowWiebe2019,KieferovaSchererBerry2019,BerryChildsSuEtAl2020}, where time ordering prevents direct factorization. Our key idea is to recursively subdivide the time interval until the interaction times are separated. As soon as a subinterval contains a single interaction time, we stop subdividing it and block-encode the integral over the \textit{entire subinterval}, preserving the phase cancellation on that time scale (see \cref{sec:tree}). We then implement the resulting expansion using standard techniques of linear combination of unitaries (LCU) and oblivious amplitude amplification (OAA)~\cite{BerryChildsCleveEtAl2015}.

\begin{thm}[Quantum simulation of many-body Coulomb dynamics]\label{thm:total}
For every $T\geq1$ and $0<\epsilon<1/2$, we construct a quantum circuit $\mathcal C$ satisfying
\begin{equation}\label{eq:finalerror}
 \sup_{\norm{\psi}=1}
 \norm{\mathcal C\ket{0,\psi}-\ket{0}\otimes e^{-iTH_M}\ket{\psi}}\le\epsilon .
\end{equation}
The logical gate count is
\begin{equation}\label{eq:finalgate}
 \begin{cases}
 \displaystyle\Or\!\left(T\eta^5\,\operatorname{polylog}\!\left(\frac{\eta MT}{\epsilon}\right)\right) & \text{for fixed nuclei},\\[6pt]
 \displaystyle\Or\!\left(TN^5\,\operatorname{polylog}\!\left(\frac{NMT}{\epsilon}\right)\right) & \text{for coupled electron-nuclear dynamics}.
 \end{cases}
\end{equation}
\end{thm}
To see where the $\eta^5$ dependence comes from, recall that the subnormalization factor of $I_h$ scales as $\eta^2\sqrt{h}$ up to logarithmic factors. To keep the subnormalization of the truncated Dyson series of constant order for each time step, we choose $h\sim\eta^{-4}$ up to logarithmic factors. Since each time step requires only polylogarithmically many calls to our block encoding, we obtain
\begin{equation}
\begin{aligned}
G&=
\underbrace{\widetilde{\Or}\left(T\eta^4\log(M/\epsilon)\right)}_{\text{number of time steps}}
\times
\underbrace{\widetilde{\Or}\left(\eta\polylog(MT/\epsilon)\right)}_{\text{gate count per step}}\\
&=\widetilde{\Or}\left(T\eta^5\polylog(M/\epsilon)\right).
\end{aligned}
\end{equation}

For ground-state energy estimation, we use the same state-of-the-art algorithms as in prior work on first-quantized quantum simulation, e.g.,~\cite{SuBerryWiebeRubinBabbush2021}. Our gate savings come entirely from reducing the cost of Hamiltonian simulation. For a trial state with fixed nonzero overlap with the ground space of $H_M$, a total evolution time of $\Or(1/\epsilon)$ suffices to estimate the ground-state energy to additive error $\epsilon$ with constant success probability.

\cref{tab:main-gate-counts} summarizes the gate counts for both tasks. The second column retains the dependence on both the box size $\ell$ and the momentum cutoff $\Lambda_m$ through $M\asymp(\ell\Lambda_m)^3$. The last column gives the end-to-end gate counts for the whole-space problem, with both $\ell$ and $\Lambda_m$ chosen as functions of $\epsilon$ and $\eta$ (and of $T$ for dynamics) to control all spatial errors and achieve an overall error within $\epsilon$.

To account for spatial discretization errors, we combine our circuit construction with recent spatial discretization error analyses for quantum chemistry by Fang and Zhang~\cite{FangZhang2026} and Berry et al.~\cite{BerryTikkuSimonBabbush2026}. Both works establish finite-domain error estimates in terms of $\ell$, as well as basis-set errors of $\Or(M^{-1})$ for the ground-state energy and $\Or(M^{-p})$ for the time-evolved wave function at fixed $\ell$ and $T$, with different exponents $p>0$ under different regularity assumptions. Since our gate counts depend only polylogarithmically on $M$, either algebraic convergence rate yields the same scaling. Here we use the estimates of~\cite{FangZhang2026}, as they explicitly track the dependence on the system size $\eta$.
\begin{table*}[h]
\centering
\small
\setlength{\tabcolsep}{5pt}
\begin{tabular}{@{}lcc@{}}
\hline\hline
Task & Gate count with basis size $M$ & End-to-end gate count \\
\hline
\shortstack[l]{Dynamics at time $T$\\$L^2$ state error $\epsilon$}
& $\Or \left(T\eta^5\,\operatorname{polylog}\!\left(\frac{\eta MT}{\epsilon}\right)\right)$
& $\Or \left(T\eta^5\,\operatorname{polylog}\!\left(\frac{\eta T}{\epsilon}\right)\right)$ \\[6pt]
\shortstack[l]{Ground-state energy\\ with error $\epsilon$}
& $\Or\left(\frac{\eta^5}{\epsilon}\,\operatorname{polylog}\!\left(\frac{\eta M}{\epsilon}\right)\right)$
& $\Or \left(\frac{\eta^5}{\epsilon}\,\operatorname{polylog}\!\left(\frac{\eta}{\epsilon}\right)\right)$ \\
\hline\hline
\end{tabular}
\caption{Logical gate counts for the interaction-picture Dyson algorithm for neutral molecules with $\eta$ electrons and fixed nuclei. The middle column retains the basis size $M$. Note that $M^{1/3} \asymp \ell \Lambda_m $, with box side length $\ell$ and momentum cutoff $\Lambda_m$. The final column has accounted for the spatial discretization error for each task to achieve whole-space error at most $\epsilon$~\cite[Corollaries~17 and~19]{FangZhang2026}. Both counts assume a prepared input state. 
For ground-state energy estimation, the table assumes constant overlap between the trial state and the ground space of $H_M$. For general nonzero overlap $\gamma$, the gate count acquires an additional multiplicative factor of $\widetilde{\Or}(\gamma^{-1})$~\cite{LinTong2020,DongLinTong2022,BerryTongKhattarWhiteKimLowEtAl2025,KingLowBabbushSommaRubin2026,MandeDeWolf2026,JefferyWitteveen2026}. }
\label{tab:main-gate-counts}
\end{table*}

\section{From continuum intuition to efficient circuit design}\label{sec:main-ideas}

We now explain the key ideas behind our circuit construction. We begin with the intuition from the continuum and show how it leads to a block encoding whose subnormalization factor grows only logarithmically with the basis size.

\[
\underbrace{\text{Kato smoothing}}_{\text{Continuum intuition}}
\longrightarrow
\underbrace{\text{Phase cancellation}}_{\text{Plane-wave basis}}
\longrightarrow
\underbrace{\text{Resummation}}_{\text{Efficient block encoding}}
\]

\subsection{Continuum intuition from Kato smoothing}
Let $T>0$ be the total evolution time. We divide $[0,T]$ into $L$ equal steps of length $h=T/L$ and set $t_j=jh$ for $j=0,\ldots,L$, so that $t_0=0$ and $t_L=T$. 
The interaction-pictured dynamics is
\begin{equation}
    e^{-iT H} = e^{-iTA} \mathcal{T} e^{-i \int_0^T H_I(s) \, ds}
    = 
    e^{-iTA} \mathcal{T} e^{-i \int_{t_{L-1}}^{t_L} H_I(s) \, ds}
    \cdots 
    \mathcal{T} e^{-i \int_{t_0}^{t_1} H_I(s) \, ds}.
\end{equation}
As each of the unitaries can be decomposed into
\begin{equation}
\mathcal{T} e^{-i\int_{t_j}^{t_{j+1}}H_I(s)\,ds} = e^{it_j A} \mathcal{T} e^{-i\int_{0}^{h}H_I(s)\,ds} e^{-i t_j A},
\end{equation}
we have
\begin{equation}
   e^{-iT H} = \left( e^{-ihA}  \mathcal{T} e^{-i\int_{0}^{h}H_I(s)\,ds}  \right)^L.
\end{equation}
Therefore, it suffices to implement the short-time evolution, which, as we show in \cref{sec:tree}, reduces to block-encoding the time integral in \cref{eq:integral_H_I} over subintervals of $[0,h]$.

The key intuition comes from the continuum. Let us keep spatial variables continuous for now. In our case, we have 
\begin{equation}
A=-\frac12\sum_{i=1}^{\eta}\Delta_{x_i},
\quad
B=\sum_{i<j}\frac{c_{ij}}{|x_i-x_j|},
\end{equation}
The key observation is that although the interaction-picture Hamiltonian $H_I(s)$ is unbounded at every instant, its time integral defines a bounded operator on $L_x^2$. This follows from the intrinsic supersmoothing property of the Coulomb potential under free propagation (see, e.g.,~\cite{KatoYajima1989,BezSugimoto2017} and its applications to quantum simulation \cite{FangYoon2026,FangZhang2026yukawa}).

\begin{lemma}[Kato supersmoothing]
\label{lem:kato-smoothing}
For every $\psi_0\in L^2(\mathbb R^3)$,
\begin{equation}
    \int_{\mathbb R}
    \left\|\frac{1}{|x|}e^{is\Delta}\psi_0\right\|_{L_x^2}^2
    \,\mathrm{d}s
    \leq \pi \|\psi_0\|_{L_x^2}^2.
\end{equation}
\end{lemma}

For every $\psi_0\in L^2(\mathbb R^{3\eta})$, we have
\begin{equation}
\begin{aligned}
    &\left\|\int_0^h H_I(s)\psi_0\,\mathrm{d}s\right\|_{L_x^2}
    = 
    \left\|\int_0^h e^{isA}Be^{-isA}\psi_0\,\mathrm{d}s
    \right\|_{L_x^2}
    \leq 
    \sum_{i<j}|c_{ij}|
    \int_0^h
    \left\|\frac{e^{-isA}\psi_0}{|x_i-x_j|}\right\|_{L_x^2}
    \,\mathrm{d}s
    \\
     \leq & 
    \sqrt{h}\sum_{i<j}|c_{ij}|
    \left(
    \int_0^h
    \left\|\frac{e^{-isA}\psi_0}{|x_i-x_j|}\right\|_{L_x^2}^2
    \,\mathrm{d}s
    \right)^{1/2}
    \leq 
    \sqrt{\pi h}\sum_{i<j}|c_{ij}|
    \|\psi_0\|_{L_x^2}.
\end{aligned}
\end{equation}
Here, the first inequality follows from unitarity and the triangle inequality. In the last two inequalities, we follow the argument in~\cite{FangZhang2026yukawa,FangYoon2026} and combine the Cauchy-Schwarz inequality in time with Kato smoothing (\cref{lem:kato-smoothing}) in the relative coordinate $x_i-x_j$ to gain a factor of $\sqrt{h}$.
Consequently, letting $c_0=\max_{i<j}|c_{ij}|$, we have
\begin{equation}\label{eq:integrated-interaction-bound}
    \left\|\int_0^h H_I(s)\,\mathrm{d}s
    \right\|_{L_x^2\to L_x^2}
    \leq  \frac{\sqrt{\pi}}{2}c_0\eta(\eta-1)\sqrt{h}.
\end{equation}
More concretely, we have the upper bound as $\sqrt{\pi h} W$, where the sum of total interaction weights $W = \sum_{i<j}|c_{ij}|$.
This bound holds for every $h>0$, without any regularity or energy assumption on the initial state. This continuum intuition suggested that by block encoding the time integral in \cref{eq:integral_H_I}, we \ul{might avoid a polynomial dependence of the subnormalization factor on the basis size}.

\subsection{Phase cancellation in the plane-wave basis}
Consider $\eta\geq 2$ particles in a periodic box of side length $\ell$. We use $M=(2m+1)^3$ plane waves per particle and write $k=(k_1,\ldots,k_\eta)$, where $k_i\in\{-m,\ldots,m\}^3$. We denote by $A_M$ and $B_M$ the plane-wave Galerkin discretizations of the kinetic operator $A$ and the potential operator $B$, respectively. Let $\kappa=2\pi/\ell$ denote the corresponding momentum grid spacing. We have
\begin{equation}\label{eq:H}
    H_M=A_M+B_M,\quad
    A_M\ket{k}=E_k\ket{k},\quad
    E_k=\frac{\kappa^2}{2}\sum_{i=1}^{\eta}|k_i|^2.
\end{equation}
The corresponding interaction-picture Hamiltonian and its time integral are given by
\begin{equation}\label{eq:def_I_h}
    H_{I,M}(s)=e^{isA_M}B_Me^{-isA_M},
    \quad
    I_h:=\int_0^h H_{I,M}(s)\,\mathrm{d}s.
\end{equation}
Since $A_M$ is diagonal in the plane-wave basis, we have
\begin{equation}
    \bra{q}H_{I,M}(s)\ket{k}
    =(B_M)_{qk}\,e^{is(E_q-E_k)}.
\end{equation}
Therefore, the time integral can be computed analytically,
\begin{equation}
    \int_0^h e^{is(E_q-E_k)}\,\mathrm{d}s
    =\frac{e^{ih(E_q-E_k)}-1}{i(E_q-E_k)}
    =h\,e^{ih(E_q-E_k)/2}
    \sinc\!\left(\frac{h(E_q-E_k)}{2}\right),
\end{equation}
where $\sinc(x)=\sin(x)/x$ and $\sinc(0)=1$ (with $0$ defined via continuation). Hence,
\begin{equation}\label{eq:sinc}
    (I_h)_{qk}
    =(B_M)_{qk}\,h\,e^{ih(E_q-E_k)/2}
    \sinc\!\left(\frac{h(E_q-E_k)}{2}\right).
\end{equation}
Using the fact that $|\sinc(x)|\leq\min\{1,1/|x|\}$, we have the bound
\begin{equation}\label{eq:sinc-bound}
    \left|(I_h)_{qk}\right|
    \leq
    \left|(B_M)_{qk}\right|
    \min\left\{h,\frac{2}{|E_q-E_k|}\right\}.
\end{equation}
This serves as the starting point for our circuit construction. Essentially, when the two energies are close, their relative phases do not change much on the whole $[0,h]$. The amplitude accumulates coherently to approximately $h|(B_M)_{qk}|$. On the other hand, if the kinetic energy difference is large, the phase oscillates rapidly within the interval, and the destructive interference leads to an amplitude bound of roughly $\Or\left(|(B_M)_{qk}|/|E_q - E_k|\right)$. This cancelation is the key. However, the obsevation alone is not enough, \ul{we need to build such a cancellation phenomenon into our circuit construction}. Note that if one simply applies the sinc factor within the standard Coulomb block encoding, the normalization would remain polynomial in basis (essentially unchanged from the prior ways).

\subsection{Exploiting phase cancellation through resummation}
In this part, we discuss the resummation we use, which is the key idea for the circuit. For every $h>0$, this resummation allows us to efficiently construct a block encoding of $I_h$ with a subnormalization factor of $\Or(\eta^2(\sqrt{h}+(h/\ell)\log(2M)))$, which depends \ul{only logarithmically on the basis size}. In comparison, applying quadrature to the standard Coulomb block encoding gives a subnormalization factor of $\Or(h\eta^2\Lambda_m)$.

\paragraph{Coulomb matrix elements in the plane-wave basis.}
To see how this resummation works, let us first examine the structure of the Coulomb interaction in the plane-wave basis. We write
\begin{equation}
    B_M=\sum_{i<j}B_M^{(ij)},
\end{equation}
where $B_M^{(ij)}$ is the Galerkin projection of $c_{ij}G_\ell(x_i-x_j)$, with $G_\ell$ denoting the mean-zero periodic Coulomb kernel. For the electronic gate counts, we take $c_{ij}=1$. We discuss the cost of other interaction coefficients and fixed nuclei in \cref{sec:inputs}.

Each Fourier mode $e^{i\kappa\nu\cdot(x_i-x_j)}$ transfers momentum $\kappa\nu$ from particle $j$ to particle $i$, leaving all other particle momenta unchanged. Consequently, the only nonzero matrix elements of $B_M^{(ij)}$ are of the form
\begin{equation}\label{eq:transfer}
    (B_M^{(ij)})_{qk}=\frac{c_{ij}}{\pi\ell|\nu|^2},
    \quad
    q_i=k_i+\nu,\quad q_j=k_j-\nu,\quad
    q_a=k_a\quad(a\ne i,j),
\end{equation}
where $\nu\in\mathbb Z^3\setminus\{0\}$ is the momentum transfer index and $q$ must lie in the retained plane-wave basis. The corresponding kinetic energy difference is
\begin{equation}\label{eq:gap}
\begin{aligned}
    E_q-E_k
    &=\frac{\kappa^2}{2}
    \left(|k_i+\nu|^2+|k_j-\nu|^2-|k_i|^2-|k_j|^2\right)\\
    &=\kappa^2\nu\cdot(k_i-k_j+\nu).
\end{aligned}
\end{equation}
Combining \cref{eq:sinc-bound,eq:transfer}, we obtain
\begin{equation}\label{eq:transfer-bound}
    |(I_h)_{qk}|
    \leq
    \frac{|c_{ij}|}{\pi\ell|\nu|^2}
    \min\left\{h,\frac{2}{|E_q-E_k|}\right\}.
\end{equation}
\paragraph{Resummation by momentum transfer and energy difference.}
This expression naturally suggests grouping the matrix elements according to two quantities, the magnitude of the momentum transfer $|\nu|$ and the kinetic energy difference $|E_q-E_k|$.

Specifically, we decompose $I_h$ as
\begin{equation}\label{eq:beta}
    I_h=\sum_\beta I_\beta,
    \quad
    \beta=((i,j),r,u).
\end{equation}
Each $I_\beta$ retains precisely the matrix elements of $I_h$ specified by the following three labels.
\begin{enumerate}
    \setlength{\itemsep}{1pt}\setlength{\parskip}{0pt}\setlength{\topsep}{2pt}
    \item The \textbf{pair \boldmath$(i,j)$} specifies the Coulomb interaction term $B_M^{(ij)}$, which also identifies the two particles exchanging momentum.
    \item The \textbf{integer \boldmath$r$} $\geq0$ specifies the magnitude of the momentum transfer through the dyadic shell $R\leq\norm{\nu}_\infty<2R$, where $R=2^r$ and $\norm{\nu}_\infty=\max_{1\leq a\leq3}|\nu_a|$.
    \item The \textbf{integer \boldmath$u$} $\geq0$ specifies the magnitude of the kinetic energy difference. For $u=0$, we have $h|E_q-E_k|\leq1$. For $u\geq1$, we have $2^{u-1}<h|E_q-E_k|\leq2^u$.
\end{enumerate}
It suffices to take $2^r\leq2m$ and $0\leq u\leq\lceil\log_2\max\{1,3h\kappa^2m^2\}\rceil$, since $|\nu|_\infty\leq2m$ and $|E_q-E_k|\leq3\kappa^2m^2$. Empty bins may be retained.

For each bin $\beta$, let $S_\beta$ be the number of candidate slots allocated to each row and column, including padding, and let $b_\beta$ be an upper bound on the magnitude of each matrix element in that bin. The column and row state preparations each contribute a factor of $1/\sqrt{S_\beta}$ and a square root of the normalized entry magnitude. Their overlap therefore encodes $I_\beta/(S_\beta b_\beta)$. Combining the bins via a linear combination of unitaries (LCU)~\cite{ChildsWiebe2012,BerryChildsCleveEtAl2015,GilyenSuLowEtAl2019} gives the subnormalization factor
\begin{equation}\label{eq:alpha}
    \alpha_h=\sum_\beta\alpha_\beta,
    \quad
    \alpha_\beta=S_\beta b_\beta.
\end{equation}

\paragraph{Bounding the subnormalization factor.}
In \cref{sec:resum}, we will show that $S_\beta$ and $b_\beta$ can be chosen such that
\begin{equation}\label{eq:entry}
    S_\beta=\Or\left(\min\left\{R^3,R^2\left(1+\frac{D_u}{R}\right)\right\}\right),
    \quad
    b_\beta=\frac{|c_{ij}|h}{\pi\ell R^2}\min\left\{1,4\cdot 2^{-u}\right\},
\end{equation}
where $D_u=2^u\ell^2/(4\pi^2h)$ is the upper bound on the kinetic energy difference in units of $(2\pi/\ell)^2$. Consequently,
\begin{equation}\label{eq:Sb}
    S_\beta b_\beta
    \lesssim \frac{|c_{ij}|h}{\ell}2^{-u}
    \min\left\{R,1+\frac{D_u}{R}\right\}.
\end{equation}
In what follows, we will sum $\beta$ in the order of $r$, $u$ and $(i,j)$.

We first sum over the momentum transfer shells (in $r$ or equivalently $R$). To see where the logarithmic dependence on the basis size comes from, we use
\begin{equation}\label{eq:min_R_Du_R_ineq}
    \min\left\{R,1+\frac{D_u}{R}\right\}
    \leq 1+\min\left\{R,\frac{D_u}{R}\right\}.
\end{equation}
The first term contributes one for each of the $1+\lfloor\log_2(2m)\rfloor=\Or(\log(2M))$ shells. For the second term, since $R$ ranges over powers of two, splitting the sum at $R=\sqrt{D_u}$ gives
\begin{equation}\label{eq:geom}
\begin{aligned}
    \sum_{R=1,2,4,\ldots}
    \min\left\{R,\frac{D_u}{R}\right\}
    &=
    \sum_{R\leq\sqrt{D_u}}R
    +\sum_{R>\sqrt{D_u}}\frac{D_u}{R}\\
    &\leq 2\sqrt{D_u}+2\sqrt{D_u}
    =4\sqrt{D_u},
\end{aligned}
\end{equation}
where both sums are geometric. The former geometric series, when nonempty, has its largest term bounded by $\sqrt{D_u}$, attained at the largest admissible $R$, while the latter has its largest term bounded by $D_u/\sqrt{D_u}$, attained at the smallest admissible $R$.
Therefore, for each fixed pair $(i,j)$ and energy bin $u$, substituting $D_u=2^u\ell^2/(4\pi^2h)$ gives
\begin{equation}
\begin{aligned}
    \sum_r S_\beta b_\beta
    &\lesssim \frac{|c_{ij}|h}{\ell}2^{-u}\left(\sqrt{D_u}+\log(2M)\right)\\
    &= |c_{ij}|\left(\frac{\sqrt{h}}{2\pi}2^{-u/2}+\frac{h}{\ell}2^{-u}\log(2M)\right),
\end{aligned}
\end{equation}
where $\log(2M)$ contributions comes from the sum of 1's in \cref{eq:min_R_Du_R_ineq}.

Second, summing over the kinetic energy differences (in $u$) and using the convergence of both geometric series $\sum_{u\geq0}2^{-u/2}$ and $\sum_{u\geq0}2^{-u}$ gives
\begin{equation}\label{eq:subnormalization}
    \sum_u\sum_r S_\beta b_\beta
    \lesssim |c_{ij}|\left(\sqrt{h}+\frac{h}{\ell}\log(2M)\right).
\end{equation}
Finally, summing over all interaction pairs (in $(i,j)$), we obtain, for every $h>0$,
\begin{equation}\label{eq:allh}
    \boxed{\alpha_h=\sum_\beta S_\beta b_\beta
    \leq C W\left(\sqrt{h}+\frac{h}{\ell}\log(2M)\right).}
\end{equation}
For uniformly bounded interaction coefficients, $W=\sum_{i<j}|c_{ij}|=\Or(\eta^2)$. The first term in \cref{eq:allh} recovers precisely the scaling in both $h$ and $\eta$ predicted by the continuum Kato smoothing estimate in \cref{eq:integrated-interaction-bound}. The second term depends only logarithmically on $M$. As we show in \cref{sec:dyson}, this allows us to retain a \ul{polylogarithmic dependence on the basis size} in the gate count for Hamiltonian simulation.

\section{Block encoding of \texorpdfstring{$I_h$}{the first integral}}\label{sec:circuit}
We now construct the circuit that realizes the subnormalization in \cref{eq:alpha}. Without loss of generality, we consider $W>0$ and omit pairs with $c_{ij}=0$. Note that if $W=0$, the system only involves the free evolution.

\subsection{The circuit and its signal block}\label{sec:signal}
The outer circuit prepares the bin label, applies the corresponding unitary, and unprepares the label. For each fixed bin the middle operation consists of column preparation, a swap of the two momentum configurations, and inverse row preparation. Both preparations use the same arithmetic for the energy and the Coulomb coefficient.

\begin{center}
\begin{minipage}{\linewidth}
\centering
\resizebox{\linewidth}{!}{%
\begin{tikzpicture}[x=1bp,y=-1bp,
    every node/.style={inner sep=0pt,outer sep=0pt,text=ink,font=\sffamily\fsize{15}},
    gate/.style={rounded corners=3bp,line width=1.25bp,minimum height=26bp,
      minimum width=48bp,inner xsep=4bp,font=\fsize{16}},
    wire/.style={draw=slate,line width=.95bp},
    rule/.style={draw=rulegray,line width=.85bp},
    heading/.style={anchor=west,font=\sffamily\bfseries\fsize{17}},
    note/.style={anchor=west,font=\sffamily\fsize{14},text=slate}]
\path[use as bounding box] (0,0) rectangle (1010,775);
\node[anchor=west,font=\sffamily\bfseries\fsize{24}] at (1,18)
  {Block encoding of the first Dyson integral};
\node[anchor=east,font=\fsize{19}] at (1009,18)
  {$\displaystyle I_h=\int_0^h e^{isA_M}B_Me^{-isA_M}\,\dd s=\sum_\beta I_\beta$};
\draw[ink,line width=1.3bp] (0,48)--(1010,48);

\node[heading] at (1,70) {(a)\quad Full circuit};
\node[note] at (156,70) {The bin register controls both preparations.};
\draw[rule] (635,62)--(635,278);
\foreach \label/\desc/\yy in {\mathsf{J}/bin/106,X/system/137,Y/endpoint/168,D/slot/199,Z/work/230,G/flags/261}{
  \node[anchor=west] at (5,\yy) {$\label$};
  \node[anchor=west,text=slate,font=\sffamily\fsize{14}] at (30,\yy) {\desc};
  \draw[wire] (121,\yy)--(556,\yy);
}
\foreach \yy in {106,168,199,230}{
  \node[anchor=east] at (116,\yy) {$\ket{0}$};
  \node[anchor=west] at (561,\yy) {$\bra{0}$};}
\node[anchor=east] at (116,261) {$\ket{00}$};
\node[anchor=west] at (561,261) {$\bra{00}$};
\node[anchor=east] at (116,137) {$\ket{\psi}$};
\node[anchor=west,font=\fsize{15}] at (561,137) {$\frac{I_h}{\alpha_h}\ket{\psi}$};
\gate{155}{106}{ink}{lcubg}{P}
\gate{523}{106}{ink}{lcubg}{P^\dagger}
\foreach \xx/\tone in {242/column,436/row}{
  \linkgate{\xx}{106}{132}{\tone}
  \readout{\xx}{106}{\tone}
  \node[anchor=west,text=\tone,font=\fsize{14}] at (\xx+7,96) {$\beta$};}
\draw[draw=column,line width=1.35bp,rounded corners=5bp,fill=columnbg]
  (185,124) rectangle (299,274);
\draw[draw=row,line width=1.35bp,rounded corners=5bp,fill=rowbg]
  (379,124) rectangle (493,274);
\node[text=column,font=\fsize{21}] at (242,181) {$V_{C,\beta}$};
\node[text=column,align=center,font=\sffamily\bfseries\fsize{15}] at (242,219) {Column\\preparation};
\node[text=row,font=\fsize{21}] at (436,181) {$V_{R,\beta}^{\dagger}$};
\node[text=row,align=center,font=\sffamily\bfseries\fsize{15}] at (436,219) {Inverse row\\preparation};
\linkgate{339}{137}{168}{swapcolor}
\crosswire{339}{137}{swapcolor}\crosswire{339}{168}{swapcolor}
\node[text=swapcolor,font=\sffamily\bfseries\fsize{12}] at (339,185) {SWAP};
\draw[slate,line width=.9bp] (185,283)--(185,289)--(493,289)--(493,283);
\node[font=\sffamily\bfseries\fsize{13},text=slate] at (339,302) {SELECT};
\node[heading] at (658,70) {LCU weights};
\node[anchor=west,font=\fsize{17}] at (658,110)
  {$\displaystyle P\ket{0}=\sum_\beta\sqrt{\frac{\alpha_\beta}{\alpha_h}}\,\ket{\beta}$};
\node[anchor=west,font=\fsize{16}] at (658,152)
  {$\displaystyle \alpha_\beta=S_\beta b_\beta,\quad \alpha_h=\sum_\beta S_\beta b_\beta$};
\node[anchor=west] at (658,189) {$\beta=((i,j),r,u)$};
\node[note] at (658,215) {Pair $(i,j)$, transfer shell $r$, energy-gap bin $u$};
\node[note] at (658,242) {$S_\beta$ \quad Padded slots per row and column};
\node[note] at (658,268) {$b_\beta$ \quad Upper bound on $\lvert(I_\beta)_{qk}\rvert$};
\node[note] at (658,295) {The zero bras select the signal block.};
\draw[rule] (0,319)--(1010,319);

\node[heading] at (1,339) {(b)\quad SELECT for a fixed $\beta$};
\node[anchor=west,text=column,font=\sffamily\bfseries\fsize{15}] at (269,339) {Column preparation};
\node[anchor=west,text=row,font=\sffamily\bfseries\fsize{15}] at (599,339) {Inverse row preparation};
\readout{821}{339}{slate}\node[note] at (833,339) {Read};
\zeroctrl{889}{339}{slate}\node[note] at (901,339) {Control on 0};
\capgate{97}{column}{Move pair\\to front}
\capgate{157}{column}{Uniform\\slots}
\capgate{216}{column}{Find\\$q$}
\capgate{274}{column}{Compute\\$f$}
\capgate{332}{column}{Rotate\\and phase}
\capgate{390}{column}{Clear\\work}
\capgate{448}{column}{Erase\\slot}
\capgate{508}{swapcolor}{Swap\\$X,Y$}
\capgate{568}{row}{Restore\\row slot}
\capgate{626}{row}{Compute\\$|f|$}
\capgate{684}{row}{Undo\\rotation}
\capgate{742}{row}{Clear\\work}
\capgate{800}{row}{Clear\\$k$}
\capgate{859}{row}{Unprepare\\slots}
\capgate{919}{row}{Restore\\order}
\draw[column,line width=1.45bp] (67,389)--(475,389);
\draw[swapcolor,line width=1.45bp] (481,389)--(535,389);
\draw[row,line width=1.45bp] (541,389)--(949,389);
\fill[swapbg,rounded corners=4bp] (482,395) rectangle (534,466);
\foreach \label/\yy in {X/411,Y/450,D/489,Z/528,g_C/567,g_R/606}{
  \node[anchor=west,font=\fsize{16}] at (4,\yy) {$\label$};
  \draw[wire] (62,\yy)--(955,\yy);}
\foreach \yy in {450,489,528,567,606}{
  \node[anchor=east] at (57,\yy) {$\ket{0}$};
  \node[anchor=west] at (961,\yy) {$\bra{0}$};}
\node[anchor=east] at (57,411) {$\ket{k}$};
\node[anchor=west] at (961,411) {$\bra{q}$};
\node[gate,draw=column,fill=columnbg,text=column,minimum width=58bp,minimum height=65bp,inner xsep=2bp,font=\sffamily\bfseries\fsize{14}] at (97,430.5) {Route};
\gate{157}{489}{column}{columnbg}{U_S}
\candidate{216}{column}{columnbg}{q}
\entryoracle{274}{column}{columnbg}{C}{}
\linkgate{332}{528}{567}{column}\readout{332}{528}{column}
\gate{332}{567}{column}{columnbg}{R_C}
\entryoracle{390}{column}{columnbg}{C}{^\dagger}
\slotxor{448}{column}{columnbg}{567}{C}
\linkgate{508}{411}{450}{swapcolor}\crosswire{508}{411}{swapcolor}\crosswire{508}{450}{swapcolor}
\slotxor{568}{row}{rowbg}{606}{R}
\entryoracle{626}{row}{rowbg}{R}{}
\linkgate{684}{528}{606}{row}\readout{684}{528}{row}
\gate{684}{606}{row}{rowbg}{R_R^\dagger}
\entryoracle{742}{row}{rowbg}{R}{^\dagger}
\candidate{800}{row}{rowbg}{k}
\gate{859}{489}{row}{rowbg}{U_S^\dagger}
\node[gate,draw=row,fill=rowbg,text=row,minimum width=58bp,minimum height=65bp,inner xsep=2bp,font=\sffamily\bfseries\fsize{14}] at (919,430.5) {Unroute};
\node[note] at (4,638) {$U_S$ prepares $S_\beta$ uniform slots. The oracles $O_C,O_R$ also check validity. The two slot indices $d_C(k,q)$ and $d_R(q,k)$ may differ.};
\node[note] at (4,660) {Success has flags $00$. Column and row failures have orthogonal flags $10$ and $01$, so only the matching endpoints contribute.};
\draw[rule] (0,678)--(1010,678);
\node[heading] at (3,725) {(c)\quad Signal amplitude};
\node[anchor=west,font=\fsize{16}] at (3,755) {$f=(I_\beta)_{qk}$};
\node[font=\fsize{18}] at (575,720) {%
  $\displaystyle
  \textcolor{column}{\frac{e^{i\arg f}}{\sqrt{S_\beta}}\sqrt{\frac{|f|}{b_\beta}}}
  \ \times\ 
  \textcolor{row}{\frac{1}{\sqrt{S_\beta}}\sqrt{\frac{|f|}{b_\beta}}}
  \ =\ \frac{f}{S_\beta b_\beta}
  \quad\xrightarrow{\ \mathrm{LCU}\ }\quad
  \sum_\beta\frac{\alpha_\beta}{\alpha_h}\frac{(I_\beta)_{qk}}{\alpha_\beta}
  \ =\ \frac{(I_h)_{qk}}{\alpha_h}$};
\node[note] at (252,764) {The column supplies the phase. Each side supplies one square root of the magnitude.};
\end{tikzpicture}
}

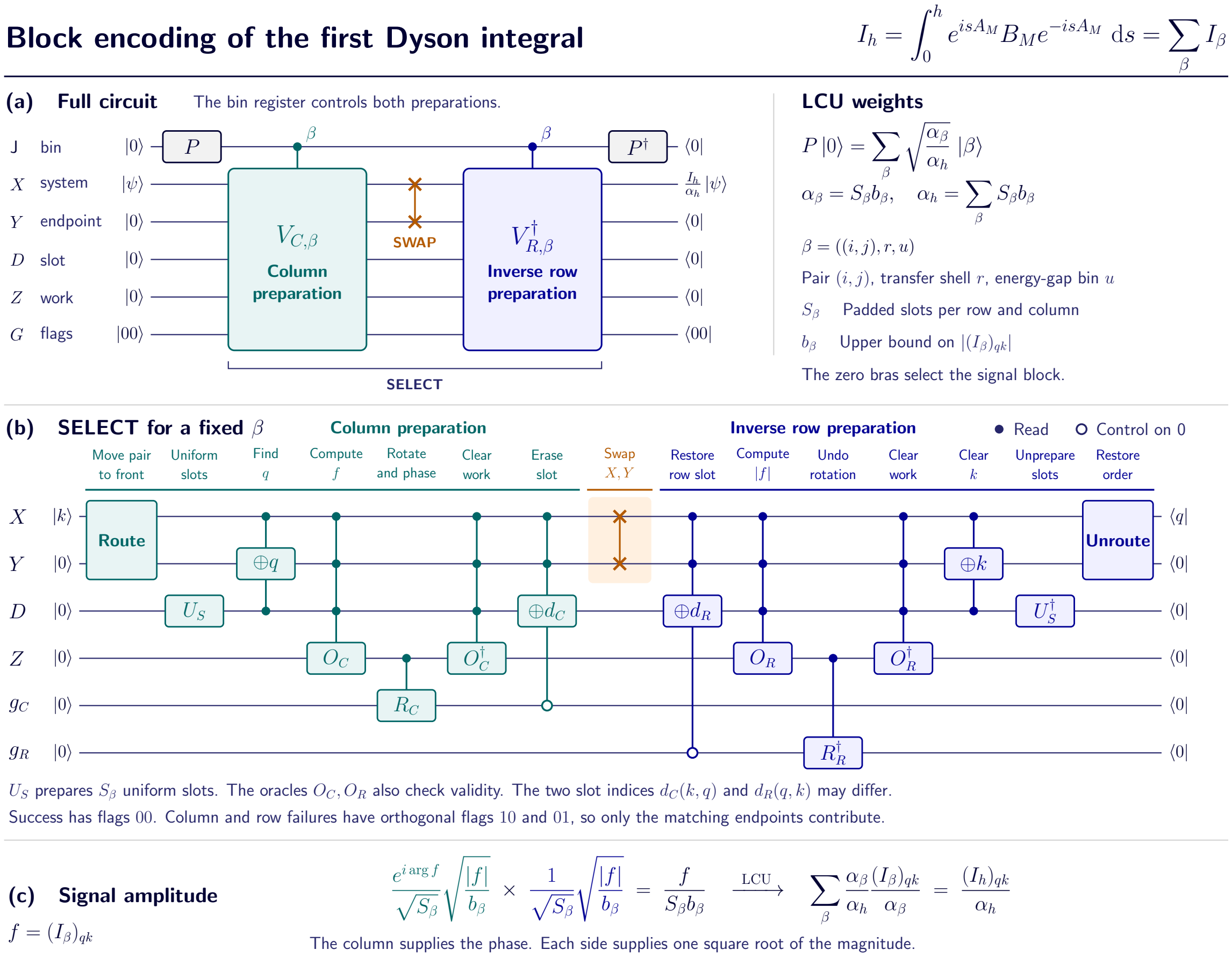
\captionof{figure}{Block encoding of $I_h$. Panel (b) expands the \textsc{select} block of (a) for one value of $\beta$. \textsf{Route} moves particles $i,j$ to the first two positions in both $X$ and $Y$, and \textsf{Unroute} restores the original ordering. The system and candidate registers contain full momentum configurations. The two flags are shown separately in (b). Panel (c) gives the matrix element of the signal block.}\label{fig:circuit}
\end{minipage}
\end{center}

Here we show that the circuit block-encodes $I_h$ with subnormalization factor $\alpha_h$, assuming exact arithmetic. The effects of finite-precision arithmetic are analyzed in \cref{app:oracle,app:rotation,app:tree}.

Write $f=(I_\beta)_{qk}$ and suppress the bin register temporarily. As shown in \cref{sec:resum}, each valid transition $k\to q$ in bin $\beta$ occupies exactly one slot in column $k$ and one in row $q$. We use the register order $X,Y,D,Z,g_C,g_R$ of \cref{fig:circuit}. The controlled additions denoted by $\oplus$ are bitwise XORs. We label momenta by the original particle indices throughout. After \textsf{Route}, the column circuit acts as
\begin{equation}\label{eq:column1}
 \ket{k,0,0}\ \xrightarrow{U_S}\ \frac{1}{\sqrt{S_\beta}}\sum_{d=0}^{S_\beta-1}\ket{k,0,d}
 \ \xrightarrow{\oplus q}\ \frac{1}{\sqrt{S_\beta}}\sum_{d=0}^{S_\beta-1}\ket{k,q(k,d),d}.
\end{equation}
For a valid slot, $O_C$ writes the rotation data into $Z$. Applying $R_C$ maps the flag $\ket{0}$ to
\begin{equation}\label{eq:rotation}
 e^{i\arg f}\sqrt{\frac{|f|}{b_\beta}}\,\ket{0}
 +\sqrt{1-\frac{|f|}{b_\beta}}\,\ket{1}.
\end{equation}
We set $\arg 0=0$. An invalid slot has zero success amplitude. After $O_C^\dagger$ clears $Z$, we recover $d_C(k,q)$ from the two endpoints and XOR it into $D$ when $g_C=0$. On success the slot is now zero. Thus
\begin{equation}\label{eq:col}
 V_{C,\beta}\ket{k,0,0,0,00}
 =\sum_{q:f\ne0} e^{i\arg f}\sqrt{\frac{|f|}{S_\beta b_\beta}}\ket{k,q,0,0,00}
 +\ket{\mathrm{fail}_C},
\end{equation}
where the failure term has flags $10$. The forward row preparation starts at $q$, uses the reverse transfer and omits the phase. It gives
\begin{equation}\label{eq:row}
 V_{R,\beta}\ket{q,0,0,0,00}
 =\sum_{k:f\ne0}\sqrt{\frac{|f|}{S_\beta b_\beta}}\ket{q,k,0,0,00}
 +\ket{\mathrm{fail}_R},
\end{equation}
where the failure term has flags $01$. The slot labels may differ for the two preparations. Clearing them before taking the overlap makes the success labels agree after exchanging $X,Y$. Since the failure flags are orthogonal,
\begin{equation}\label{eq:overlap}
 \bra{q,0}V_{R,\beta}^\dagger\,\mathrm{SWAP}_{XY}\,V_{C,\beta}\ket{k,0}
 =\sqrt{\frac{|f|}{S_\beta b_\beta}}\,e^{i\arg f}\sqrt{\frac{|f|}{S_\beta b_\beta}}
 =\frac{(I_\beta)_{qk}}{\alpha_\beta}.
\end{equation}
Here and below a single zero denotes all indicated ancillas. If $f=0$, the overlap vanishes. The circuit implements \cref{eq:overlap} for all $q,k$ simultaneously.

Finally, the two outer operations and the bin-controlled unitary are
\begin{equation}\label{eq:lcu}
 P\ket{0}=\sum_\beta\sqrt{\frac{\alpha_\beta}{\alpha_h}}\ket{\beta},\quad
 \mathrm{SELECT}=\sum_\beta\ket{\beta}\bra{\beta}\otimes
 V_{R,\beta}^\dagger\,\mathrm{SWAP}_{XY}\,V_{C,\beta}.
\end{equation}
On unused binary labels, we extend $\mathrm{SELECT}$ by the identity.
The routing permutations are included in the preparations. Projecting all ancillas of $U_h=(P^\dagger\otimes\mathbf1)\,\mathrm{SELECT}\,(P\otimes\mathbf1)$ onto zero gives the LCU block
\begin{equation}\label{eq:signal}
 \boxed{(\bra{0}\otimes\mathbf1)U_h(\ket{0}\otimes\mathbf1)
 =\sum_\beta\frac{\alpha_\beta}{\alpha_h}\frac{I_\beta}{\alpha_\beta}
 =\frac{I_h}{\alpha_h},\quad \alpha_h=\sum_\beta S_\beta b_\beta.}
\end{equation}
Although each matrix enters \cref{eq:beta} with coefficient one, its normalized block must be weighted by $\alpha_\beta$. This explains why $P$ is generally nonuniform.

\subsection{Gate count for one block encoding}\label{sec:cost}
We count logical Clifford+$T$ gates without quantum random access memory. The system register uses $3\eta\lceil\log_2(2m+1)\rceil=\Or(\eta\log M)$ qubits. For error $\delta$ in the normalized block, the arithmetic word length can be taken to be
\begin{equation}\label{eq:width}
 \boxed{w=\Or\!\left(\log\frac{\eta M}{\delta}\right).}
\end{equation}
Here $0<\delta<1/2$. We take the physical parameters as known to the compiler and assume that $\ell,\ell^{-1},h,h^{-1}$ are polynomially bounded in $\eta M/\delta$. We include guard bits in $w$. The table counts both directions of every reversible operation.

\begin{center}
\begin{minipage}{\linewidth}
\captionof{table}{Operations in \cref{fig:circuit}, in execution order. The costs in this table are for electron-electron interactions. Both routing operations act on the two momentum registers. Here $f=(I_\beta)_{qk}$.}\label{tab:gates}
\small
\renewcommand{\arraystretch}{1.14}
\setlength{\tabcolsep}{4pt}
\begin{tabularx}{\linewidth}{@{}lXll@{}}
\toprule
Operation & Action & Gate count & Construction\\
\midrule
$P$ & Prepare the weighted bin register. & $\Or(w^3)$ & \cref{app:prepare}\\
Route & Move particles $i,j$ to the first two positions. & $\Or(\eta\log M)$ & \cref{app:route}\\
$U_S$ & Prepare $S_\beta$ slots uniformly. & $\Or(w^2)$ & \cref{app:slot}\\
$\oplus q$ & Compute the candidate $q$ from $k,d_C$. & $\Or(\eta\log M+w^2)$ & \cref{app:slot}\\
$O_C$ & Check validity and compute angles for $f$. & $\Or(w^3)$ & \cref{app:oracle}\\
$R_C$ & Apply the rotation and phase to $g_C$. & $\Or(w^2)$ & \cref{app:rotation}\\
$O_C^\dagger$ & Clear the column workspace. & $\Or(w^3)$ & \cref{app:oracle}\\
$\oplus d_C$ & Erase the slot on column success. & $\Or(w^2)$ & \cref{app:slot}\\
$\mathrm{SWAP}$ & Exchange $X$ and $Y$. & $\Or(\eta\log M)$ & \cref{app:route}\\
$\oplus d_R$ & Recover the row slot when $g_R=0$. & $\Or(w^2)$ & \cref{app:slot}\\
$O_R$ & Compute validity and the angle for $|f|$. & $\Or(w^3)$ & \cref{app:oracle}\\
$R_R^\dagger$ & Apply the inverse rotation to $g_R$. & $\Or(w^2)$ & \cref{app:rotation}\\
$O_R^\dagger$ & Clear the row workspace. & $\Or(w^3)$ & \cref{app:oracle}\\
$\oplus k$ & Clear the candidate $k$ using $q,d_R$. & $\Or(\eta\log M+w^2)$ & \cref{app:slot}\\
$U_S^\dagger$ & Undo the uniform slot preparation. & $\Or(w^2)$ & \cref{app:slot}\\
Unroute & Restore the particle ordering. & $\Or(\eta\log M)$ & \cref{app:route}\\
$P^\dagger$ & Undo the bin preparation. & $\Or(w^3)$ & \cref{app:prepare}\\
\midrule
\multicolumn{2}{@{}l}{\textbf{One block encoding of $I_h$}} & \multicolumn{2}{l@{}}{$\boldsymbol{\Or(\eta\log M+w^3)}$}\\
\bottomrule
\end{tabularx}
\end{minipage}
\end{center}

\section{Time-ordered Dyson simulation}\label{sec:dyson}

In general, $H_{I,M}(s_1)$ and $H_{I,M}(s_2)$ do not commute. Already at second order, $I_h^2/2$ averages the two possible orders of the interactions. To preserve the order, we divide the time interval in half. If one interaction occurs in each half, their order is fixed, and the integral factors exactly. If both occur in the same half, we subdivide that half. We stop subdividing an interval as soon as it contains a single interaction and use the circuit of \cref{fig:circuit} on the entire interval.

\subsection{Time ordering by subdivision}\label{sec:tree}
Let $h=T/L$. The exact interaction-picture step satisfies
\begin{equation}\label{eq:exact-step}
 U_I(h)=\mathcal T\exp\!\left(-i\int_0^h H_{I,M}(s)\,\dd s\right),\quad
 e^{-iTH_M}=\left(e^{-ihA_M}U_I(h)\right)^L.
\end{equation}
For each interval $Q=[a,a+s]$ use
\begin{equation}\label{eq:shift}
 I_Q=\int_a^{a+s}H_{I,M}(v)\,\dd v=e^{iaA_M}I_s e^{-iaA_M}.
\end{equation}
The shift costs two diagonal kinetic evolutions and leaves the subnormalization $\alpha_s$ unchanged. For example, if $Q_-,Q_+$ are the earlier and later halves of $Q$, then
\begin{equation}\label{eq:second}
 \int_{\substack{v_1<v_2\\v_1,v_2\in Q}}H_{I,M}(v_2)H_{I,M}(v_1)\,\dd v_1\dd v_2
 =I_{Q_+}I_{Q_-}
 +\sum_{Q'\in\{Q_-,Q_+\}}\int_{\substack{v_1<v_2\\v_1,v_2\in Q'}}H_{I,M}(v_2)H_{I,M}(v_1)\,\dd v_1\dd v_2.
\end{equation}

Subdivide $[0,h]$ to depth $J$, with intervals of length $s_d=h/2^d$ at depth $d$. Temporarily omit configurations in which two or more integration times lie in the same finest cell. Let $D_{Q,k}$ denote the ordered integral of degree $k$ on $Q$ after this omission, without the factor $(-i)^k$. Thus $D_{Q,0}=\mathbf1$, $D_{Q,1}=I_Q$ at every depth, and $D_{Q,k}=0$ for $k\ge2$ at depth $J$. Splitting according to the number $a$ of insertions in the earlier half gives
\begin{equation}\label{eq:split}
 D_{Q,k}=\sum_{a=0}^k D_{Q_+,k-a}D_{Q_-,a},\quad k\ge2,\quad d<J .
\end{equation}
In particular, the degree-one term is always encoded directly. Replacing it by a sum of all its descendants would lose the cancellation in \cref{eq:sinc}.

We first bound the error due to the omitted configurations. Summing all retained degrees is equivalent to expanding the ordered product of $\mathbf1-iI_Q$ over the finest cells, later times on the left. With $\lambda\ge\norm{B_M}$ and $\tau=h/2^J$, the integral equation for the exact unitary on a cell gives
\begin{equation}\label{eq:cell}
 \norm{U_I(Q)-(\mathbf1-iI_Q)}\le\int_0^\tau\lambda^2 v\,\dd v=\tfrac12\lambda^2\tau^2,\quad
 \norm{\mathbf1-iI_Q}\le\sqrt{1+\lambda^2\tau^2}.
\end{equation}
Here $U_I(Q)$ denotes the time-ordered evolution on $Q$ and $I_Q$ is Hermitian. Telescoping over the $2^J$ cells yields
\begin{equation}\label{eq:cell-error}
 \left\|U_I(h)-\sum_{k\ge0}(-i)^kD_{[0,h],k}\right\|\le x e^x,\quad
 x=\frac{\lambda^2h^2}{2^{J+1}}.
\end{equation}
The Coulomb row sum in \cref{eq:transfer} allows $\lambda=CWm/\ell$, since a shell of radius $R$ contributes at most $CWR/\ell$. This norm bound will enter the choice of $J$ only logarithmically.

\subsection{Subnormalization of the ordered integrals}\label{sec:weights}
For a product in \cref{eq:split} use separate signal ancillas for its factors and apply the earlier factor first. The subnormalizations multiply. For the sum they add. Consequently, we may use the same subnormalization $\gamma_{d,k}$ on every interval at depth $d$, where
\begin{equation}\label{eq:gamma}
 \begin{aligned}
 \gamma_{d,0}&=1,\quad \gamma_{d,1}=\alpha_{s_d},\quad \gamma_{J,k}=0\quad(k\ge2),\\
 \gamma_{d,k}&=\sum_{a=0}^k\gamma_{d+1,k-a}\gamma_{d+1,a}\quad(k\ge2,\ d<J).
 \end{aligned}
\end{equation}
Zero-weight terms are omitted. For instance, $\gamma_{0,2}=\sum_{d=0}^{J-1}2^d\alpha_{s_{d+1}}^2$. Applying \cref{eq:allh} with $s_{d+1}=h/2^{d+1}$ gives
\begin{equation*}
    2^d\alpha_{s_{d+1}}^2\lesssim W^2\left(h+2^{-d}\frac{h^2}{\ell^2}\log^2(2M)\right).
\end{equation*}
Summing over the $J$ levels gives an extra factor of $J$ in the first term, while the second term decays geometrically in $d$.

We claim that, for a sufficiently small absolute constant $c$,
\begin{equation}\label{eq:small}
 W^2\left((J+1)h+\frac{h^2}{\ell^2}\log^2(2M)\right)\le c
 \quad\Longrightarrow\quad
 \sum_{k\ge0}2^k\gamma_{0,k}\le\frac32 .
\end{equation}
The factor $2^k$ controls the tail in the Dyson degree. To see this, let $Y_d=\sum_{k\ge2}2^k\gamma_{d,k}$. From \cref{eq:gamma},
\begin{equation}\label{eq:Y}
 Y_J=0,\quad Y_d=2Y_{d+1}+(2\alpha_{s_{d+1}}+Y_{d+1})^2 .
\end{equation}
We prove $Y_d\le 2^{-d}/4$ by backward induction. Iterating the linear term in \cref{eq:Y} and using $(a+b)^2\le2a^2+2b^2$, we obtain
\begin{equation}\label{eq:Ybound}
 \begin{aligned}
 Y_d
 &\le 8\sum_{j=d+1}^J 2^{j-d-1}\alpha_{s_j}^2
     +2\sum_{j=d+1}^J 2^{j-d-1}Y_j^2\\
 &\le C\,2^{-d}W^2\left((J-d)h+2^{-d}\frac{h^2}{\ell^2}\log^2(2M)\right)
     +\frac{2^{-2d}}{16}\le\frac{2^{-d}}4 .
 \end{aligned}
\end{equation}
In the second inequality we used \cref{eq:allh} and the induction hypothesis. The same smallness condition ensures $2\alpha_h\le1/4$, proving \cref{eq:small}. In particular, truncating the Dyson series at degree $p$ gives
\begin{equation}\label{eq:tail}
 D^{[p]}=\sum_{k=0}^p(-i)^kD_{[0,h],k},\quad
 \norm{D^{[p]}-U_I(h)}\le x e^x+\tfrac32\,2^{-(p+1)}.
\end{equation}

\subsection{The Dyson circuit and oblivious amplitude amplification}\label{sec:OAA}
We use the interaction-picture Dyson expansion~\cite{LowWiebe2019} with the following preparation of ordered intervals. The weights in \cref{eq:gamma} are computed classically for $0\le d\le J$ and $0\le k\le p$. Only these entries are needed to prepare the truncated sum.

\begin{enumerate}
 \setlength{\itemsep}{2pt}
 \item \emph{Prepare the degree and the intervals.} Give degree $k$ probability $\gamma_{0,k}/2$ for $0\le k\le p$. Split the remaining probability equally between $+\mathbf1$ and $-\mathbf1$ so that their contributions cancel. At an occupied node of degree $k\ge2$ and depth $d$, coherently prepare the number $a$ of earlier insertions with amplitudes
 \begin{equation}\label{eq:split-prep}
 \sum_{a=0}^k
 \sqrt{\frac{\gamma_{d+1,k-a}\gamma_{d+1,a}}{\gamma_{d,k}}}\ket{a}.
 \end{equation}
 Record the split, omit empty children and keep each degree-one interval for the next operation. The sum of all current degrees is $k$, so there are at most $p$ occupied nodes at any depth.
 \item \emph{Apply the ordered product.} For each recorded degree-one interval $Q$, apply the shifted block encoding in \cref{eq:shift} in chronological order, using fresh signal ancillas. Apply the phase $(-i)^k$. The two padding branches apply their prescribed signs.
 \item \emph{Unprepare.} Reverse the interval and degree preparation, retaining the history until it is uncomputed. Along a given branch the intermediate $\gamma_{d,k}$ cancel in the product of the probabilities in \cref{eq:split-prep}. The resulting weight is $\frac12\prod_Q\alpha_{|Q|}$. Each factor in the signal block contributes $I_Q/\alpha_{|Q|}$. Summing over branches gives precisely $D^{[p]}/2$.
\end{enumerate}

Let $\mathcal V$ denote this unitary, let $\Pi$ project onto zero ancillas, and put $\mathcal R=\mathbf1-2\Pi$. One round of oblivious amplitude amplification (OAA)~\cite{BerryChildsCleveEtAl2015} uses $-\mathcal V\mathcal R\mathcal V^\dagger\mathcal R\mathcal V$. Writing $D=D^{[p]}$, its signal block and leakage satisfy
\begin{equation}\label{eq:oaa}
 Y=\frac{3D-DD^\dagger D}{2},\quad
 \mathbf1-Y^\dagger Y=\frac14(\mathbf1-D^\dagger D)^2(4\mathbf1-D^\dagger D).
\end{equation}
The first identity follows by multiplying out the two reflections, and the second by expanding $Y^\dagger Y$. If $\norm{D-U_I(h)}\le\xi\le1/2$, then $\norm{\mathbf1-D^\dagger D}\le(2+\xi)\xi$. Thus both $\norm{Y-U_I(h)}$ and the leakage amplitude $\norm{\mathbf1-Y^\dagger Y}^{1/2}$ are $\Or(\xi)$. This controls the full output vector, including the ancillas, without postselection.

\paragraph{Gate count per time step.}
At each of the $J+1$ levels, the circuit processes at most $p$ occupied intervals, even though there are $2^J$ cells at the finest level. The following table summarizes the cost of one time step with $w$-bit arithmetic, including the free evolution in \cref{eq:exact-step}.
\begin{center}
\small
\renewcommand{\arraystretch}{1.15}
\begin{tabular}{@{}ll@{}}
\toprule
Operation & Gate count\\
\midrule
Prepare and unprepare degree and intervals & $\Or((J+1)p^3w)$\\
At most $p$ shifted integral blocks & $\Or(p(J+1)(\eta w^2+w^3))$\\
One round of OAA & Two calls to $\mathcal V$, one to $\mathcal V^\dagger$ and two reflections\\
Free evolution $e^{-ihA_M}$ & $\Or(\eta w^2)$\\
\bottomrule
\end{tabular}
\end{center}
For each occupied interval there are at most $p$ possible positive degrees and $p+1$ split choices. The preparation and its inverse therefore cost $\Or(p^3w)$ gates per level (see \cref{app:tree}). For each of the $p$ possible factors, we select among $J+1$ interval lengths. The block encoding in \cref{sec:cost} costs $\Or(\eta w+w^3)$ gates, and the kinetic evolutions in \cref{eq:shift} cost $\Or(\eta w^2)$ gates. The two reflections cost at most the same order as the preparation and selection operations. Altogether, the gate count per time step is
\begin{equation}\label{eq:stepcost}
 G_{\mathrm{step}}=\Or\!\left((J+1)\left[p^3w+p(\eta w^2+w^3)\right]\right).
\end{equation}

\subsection{Proof of the main theorem}\label{sec:total}
We first prove \cref{thm:total} for fixed nuclei. We count gates for simulating $H_M$ on a prepared input and treat spatial errors separately. As shown in \cref{sec:inputs}, including the electron-nucleus interactions preserves \cref{eq:stepcost} and gives $W=\binom{\eta}{2}+\eta\sum_{\kappa'}Z_{\kappa'}=\Or(\eta^2)$.

\paragraph{Choice of parameters.}
We take $L$ steps of length $h=T/L$ and aim for an error of at most $\epsilon/(2L)$ per step before accounting for finite precision. Under the subnormalization condition in \cref{eq:small}, we have by \cref{eq:cell-error,eq:tail}
\begin{equation*}
 \norm{D^{[p]}-U_I(h)}
 \leq \underbrace{x e^x}_{\text{time-ordering error}}
 +\underbrace{\tfrac32\,2^{-(p+1)}}_{\text{Dyson truncation error}},
 \quad x=\frac{\lambda^2h^2}{2^{J+1}}.
\end{equation*}
We choose the subdivision depth $J$ to control the first term, the number of steps $L$ to ensure \cref{eq:small}, and the Dyson degree $p$ to control the second term. It suffices to choose
\begin{equation}\label{eq:choice}
 \begin{aligned}
 J&=\left\lceil\log_2\!\left[C\left(1+\frac{\lambda^2T^2}{\epsilon}\right)\right]\right\rceil,\\
 L&=\left\lceil CT\left(1+W^2(J+1)+\frac{W}{\ell}\log(2M)\right)\right\rceil,\\
 p&=\left\lceil\log_2\frac{CL}{\epsilon}\right\rceil,
 \end{aligned}
\end{equation}
where $C>0$ is an absolute constant independent of all system and discretization parameters.

\paragraph{Error analysis.}
The choice of $L$ gives $W^2(J+1)h\leq1/C$ and $(Wh/\ell)\log(2M)\leq1/C$, so \cref{eq:small} holds whenever $1/C+1/C^2\leq c$. The choices of $J$ and $p$ give
\begin{equation*}
 x\leq\frac{\epsilon}{2CL^2},\quad
 \tfrac32\,2^{-(p+1)}\leq\frac{3\epsilon}{4CL}.
\end{equation*}
Thus $\norm{D^{[p]}-U_I(h)}\leq 2\epsilon/(CL)$. By \cref{eq:oaa}, the error after amplification, including the leakage into the ancillas, is $\Or(\epsilon/(CL))$. We can therefore fix $C$ once and for all so that \cref{eq:small} holds and this error is at most $\epsilon/(2L)$. Applying $e^{-ihA_M}$ preserves this bound. Since each exact step leaves the ancillas at zero, telescoping over the $L$ steps in \cref{eq:exact-step} gives a total error of at most $\epsilon/2$ even when the ancillas are reused. Finite-precision arithmetic and gate synthesis contribute at most $\epsilon/2$ by \cref{app:rotation,app:tree}, proving \cref{eq:finalerror}.

\paragraph{Gate complexity.}
Since $\lambda=\Or(Wm/\ell)$ and $\ell\geq1$, the choices in \cref{eq:choice} give
\begin{equation*}
 J,p=\Or(w),\quad L=\Or(T\eta^4w),\quad
 w=\left\lceil C\log\frac{\eta MT}{\epsilon}\right\rceil.
\end{equation*}
In particular, $2^J/h$ is polynomially bounded in $\eta MT/\epsilon$, so this word length suffices even for the shortest intervals (see \cref{app:rotation,app:tree}). Multiplying the one-step cost in \cref{eq:stepcost} by $L$, we obtain
\begin{equation}\label{eq:explicitcost}
 G=L G_{\mathrm{step}}
 =\Or\!\left(T\eta^5w^5+T\eta^4w^6\right)
 =\Or\!\left(T\eta^5\operatorname{polylog}\!\left(\frac{\eta MT}{\epsilon}\right)\right).
\end{equation}
For coupled electron-nuclear dynamics, \cref{sec:inputs} gives an interaction weight $\Or(N^2)$ and the same one-step cost with $\eta$ replaced by $N$. Rounding the inverse masses contributes at most $\epsilon/4$ to the evolution error. Applying the preceding argument to the rounded Hamiltonian with tolerance $\epsilon/2$ gives the second bound in \cref{eq:finalgate}. \qed

\paragraph{End-to-end gate counts.}
We account for the periodization shift $c_\ell$~\cite[Eq.~(59)]{FangZhang2026} by restoring the global phase $e^{iTc_\ell}$ for dynamics and subtracting $c_\ell$ from the estimated ground-state energy. Under the respective assumptions of Fang and Zhang~\cite[Corollaries~17 and~19]{FangZhang2026}, the periodization and basis truncation errors can each be bounded by $\epsilon/3$ using
\begin{equation*}
 M=\begin{cases}
 \Or\!\left(T^{9/2}\eta^{27/2}\epsilon^{-21/4}\right) & \text{for dynamics},\\[3pt]
 \Or\!\left(\eta^{35/4}\epsilon^{-2}\right) & \text{for ground-state energy estimation}.
 \end{cases}
\end{equation*}
Since the gate counts depend only polylogarithmically on $M$, substituting these polynomial bounds into the middle column of \cref{tab:main-gate-counts} gives the last column. For constant overlap, the second row follows by summing the simulation costs in \cref{eq:finalgate} over the controlled evolutions in phase estimation, whose total duration is $\Or(1/\epsilon)$~\cite[proof of Theorem~30]{FangZhang2026}. 

\section*{Acknowledgments}
This work is supported by the U.S. Department of Energy, Office of Science, Accelerated Research in Quantum Computing Centers, Quantum Utility through Advanced Computational Quantum Algorithms, grant no. DE-SC0025572, and the NSF CAREER award DMS-2438074.

\paragraph{AI statement.}
The author developed the analytical idea, the phase cancellation techniques, and the circuit design. ChatGPT 6.2 was subsequently used to assist with the preparation of Figure~1 and Table~3, the drafting of the Appendix, proof checking, and language editing. The author takes full responsibility for the content of the manuscript.

\bibliographystyle{unsrt}
\bibliography{ref}

\appendix
\section{Construction of the circuit operations}\label{app:construction}

\subsection{Counting and indexing the candidate transfers}\label{sec:resum}
The choice of $b_\beta$ in \cref{eq:entry} follows from \cref{eq:transfer-bound} and the bin boundaries. Indeed, $|\nu|\geq R$, and for $u\geq1$ we have $2/|E_q-E_k|\leq 4h\,2^{-u}$. It remains to construct a list of $S_\beta$ candidate transfers for each column and row in which every valid transfer appears exactly once.

Fix $k$ and the pair $(i,j)$. Write $x=(k_i-k_j)/2$ and $y=x+\nu$ for the incoming and outgoing relative momentum indices. By \cref{eq:gap}, every candidate in the bin must satisfy
\begin{equation}\label{eq:relative-gap}
 \big||y|^2-|x|^2\big|=\frac{|E_q-E_k|}{\kappa^2}\le D_u .
\end{equation}

If $D_u\ge R^2/4$, the cube $[-2R,2R)^3$ provides $(4R)^3$ slots. Suppose now that $D_u<R^2/4$. Since $R\le|\nu|\le |x|+|y|\le2|y|+\sqrt{D_u}$, we have $|y|>R/4$. Choose the first coordinate $a$ maximizing $|y_a|$ and let $\sigma$ be its sign. Then $\sigma y_a\ge R/8$. For each of the six choices of $(a,\sigma)$, fix the two transverse components of $\nu$. There are $(4R)^2$ choices. The remaining integer $v=\sigma\nu_a$ satisfies
\begin{equation}\label{eq:interval}
 \left|(\sigma x_a+v)^2-\left(|x|^2-\sum_{b\ne a}y_b^2\right)\right|\le D_u,\quad
 \sigma x_a+v\ge R/8 .
\end{equation}
On this branch the derivative of the square is at least $R/4$. The allowed integers therefore form an interval of length at most $8D_u/R$, containing at most $1+\lfloor 8D_u/R\rfloor$ integers. The additive one accounts for a possible resonant lattice point even in an arbitrarily thin shell.

We allocate the following number of slots, rounded up to a power of two,
\begin{equation}\label{eq:slots}
 S_\beta^{\rm raw}=
 \begin{cases}
 (4R)^3,&D_u\ge R^2/4,\\
 6(4R)^2(1+\lfloor 8D_u/R\rfloor),&D_u<R^2/4,
 \end{cases}
 \quad S_\beta=2^{\lceil\log_2 S_\beta^{\rm raw}\rceil}.
\end{equation}
The circuit rejects padding, wrong branches, and candidates outside the bin or basis. The first-maximizer rule leaves exactly one slot for every valid transition. For a row we start at $q$ and use $-\nu$ to recover $k$. The same count applies in both directions. Rounding up to a power of two increases the count by less than a factor of two, which proves the bound on $S_\beta$ in \cref{eq:entry}.

\subsection{Bin preparation and its inverse}\label{app:prepare}
For $c_{ij}=1$, the numbers in \cref{eq:entry,eq:slots} are independent of the pair. The preparation in \cref{eq:lcu} factors as
\begin{equation}\label{eq:factorP}
 P\ket{0}
 =\frac{1}{\sqrt{\binom{\eta}{2}}}\sum_{i<j}\ket{i,j}
 \otimes\sum_{r,u}\sqrt{\frac{S_{ru}b_{ru}}{\sum_{r',u'}S_{r'u'}b_{r'u'}}}\ket{r,u}.
\end{equation}
Prepare a uniform integer $t$ from $0$ to $\binom{\eta}{2}-1$. The unique pair with
$t=(j-1)(j-2)/2+i-1$, $1\le i<j$, is recovered by integer square root and rounding. Recomputing the rank clears $t$. A uniform interval can be prepared one bit at a time. At each bit only the prefix containing the upper boundary may need a nonuniform rotation, while complete subintervals use a Hadamard gate. This costs $\Or(w^2)$ gates including synthesis.

There are $\Or(\log M)$ transfer shells and $\Or(w)$ energy bins, since $|E_q-E_k|\le C\kappa^2 m^2$ for a pair. We precompute the bin weights. Standard controlled rotations for a state of $\Or(w^2)$ components require $\Or(w^2)$ rotations~\cite{MottonenEtAl2005}, each with $\Or(w)$ Clifford+$T$ gates~\cite{KliuchnikovEtAl2013}. This gives $\Or(w^3)$ gates for $P$. All inverse operations are obtained by reversing the gate sequence and taking adjoints.

\subsection{Pair routing and the swap}\label{app:route}
Decode $i,j$ into two length-$\eta$ strings having a single one at the indicated position. A binary tree of prefix tests computes both strings with $\Or(\eta)$ gates. Controlled by these strings, swap positions $1,i$ and then $2,j$ on both $X$ and $Y$. Since $i<j$, the first swap leaves particle $j$ in place. The two selected particles now occupy fixed registers. Undo this permutation and the decoding after the inverse row preparation. Both the routing and the exchange of $X,Y$ use $\Or(\eta\log M)$ gates. Both preparations can test the input configuration once for unused binary labels, force failure on these labels and erase the test while $X$ is unchanged. We include this $\Or(\eta\log M)$ cost in the routing. The resulting integral block extends by zero outside the retained basis.

\subsection{Slot preparation, candidate generation and slot recovery}\label{app:slot}
All bin tests can use integers. In \cref{eq:relative-gap}, $|y|^2-|x|^2=|\nu|^2+(k_i-k_j)\cdot\nu$ is an integer. To avoid deciding equality with a real threshold, the circuit may choose a power of two $D_0$ between $(h\kappa^2)^{-1}$ and $4(h\kappa^2)^{-1}$ and set $D_u=2^uD_0$. For this implementation the bins are defined by $\big||y|^2-|x|^2\big|\le D_0$ or $D_{u-1}<\big||y|^2-|x|^2\big|\le D_u$ for $u\ge1$. We use these dyadic thresholds consistently in computing the slot counts, the LCU weights and the subnormalization factors throughout the circuit. The lower threshold for $u\ge1$ still implies $h|E_q-E_k|>2^{u-1}$, so \cref{eq:entry} is unchanged and \cref{eq:subnormalization,eq:allh} hold with absolute constants. For length $h/2^d$ the initial threshold is simply $2^dD_0$.

Compute $\log_2 S_\beta$ from \cref{eq:slots}, apply Hadamard gates to this many low bits of $D$, and erase the computed length. For the cube, the three coordinates are read directly from the slot. For the thin shell, decode the branch, the two transverse coordinates, and the offset by integer division. Writing $b=|x|^2-\sum_{j\ne a}y_j^2$ in \cref{eq:interval}, form the endpoints
\begin{equation}\label{eq:endpoints}
 v_{\min}=\left\lceil\max\{R/8,\sqrt{\max(0,b-D_u)}\}-\sigma x_a\right\rceil,\quad
 v_{\max}=\left\lfloor\sqrt{b+D_u}-\sigma x_a\right\rfloor .
\end{equation}
If $b+D_u<0$ the interval is empty. Intersect with $-2R\le\sigma v<2R$ and use $v=v_{\min}+\mathrm{offset}$ with the updated lower endpoint. We clear half-integer denominators before integer square roots and comparisons. A slot beyond the interval, outside the cutoff or bin, or inconsistent with the chosen maximal coordinate is invalid. Use a fixed placeholder for an invalid candidate. Recompute validity from the input and slot before rotation, using widened arithmetic to prevent wraparound.

The map $\oplus q$ XORs the candidate configuration from \cref{eq:transfer} into $Y$, including the unchanged particle labels. For $\oplus k$, use the reverse transfer. To recover $d_C$, compute $\nu=q_i-k_i$, find the prescribed branch and recover the offset $v-v_{\min}$, reversing the slot decoding. The row label $d_R$ uses the same algorithm from $q$. These functions can be extended by zero off the valid pair data. The circuit only needs to test the routed pair since the spectator labels were copied by construction. On failure the original slot is retained. Integer addition and comparison take $\Or(w)$ gates, and schoolbook multiplication, division and integer square root take $\Or(w^2)$ gates by using $\Or(w)$ steps of $\Or(w)$ gates each. Computing, copying and reversing the arithmetic changes the count by a constant factor. Copying all labels adds $\Or(\eta\log M)$ gates only to $\oplus q$ and $\oplus k$.

\subsection{Entry and validity oracles}\label{app:oracle}
The column oracle computes the validity bit and the data in \cref{eq:rotation}. The row oracle evaluates the same magnitude with the endpoints reversed. For a valid slot let $z=h(E_q-E_k)/2$. The normalized complex entry can be evaluated without dividing by a small complex number,
\begin{equation}\label{eq:scaledentry}
 \frac{f}{b_\beta}=e^{iz}g,\quad
 g=\operatorname{sgn}(c_{ij})\frac{R^2}{|\nu|^2}
 \frac{\sinc z}{\min\{1,4\cdot 2^{-u}\}},\quad |g|\le1.
\end{equation}
Use the sign of $g$ for the additional phase. A zero entry requires no phase. Only the two selected momenta enter $E_q-E_k$. For $|z|\le1$ evaluate $\sinc z$ by its Taylor series, including the value at zero. Otherwise reduce the argument of the sine modulo $2\pi$ and divide by the original $z$. On the reduced interval, $\Or(w)$ Taylor terms suffice for exponentially small error in $w$. Each multiplication takes $\Or(w^2)$ gates. The factor $2^u$ costs at most $\Or(w)$ guard bits. We clip the approximate magnitude to $[0,1]$.

For the rotation, compute $\arcsin\sqrt{\min\{|g|,1-|g|\}}$ and take the complementary angle when needed. The argument stays in $[0,1/\sqrt2]$, so the arcsine series also needs only $\Or(w)$ terms. The total is $\Or(w^3)$ gates per oracle, including the angle computation. Uncomputing the oracle after the rotation clears $Z$.

\subsection{Controlled rotations and precision}\label{app:rotation}
An angle with $w$ binary digits gives $\Or(w)$ controlled elementary rotations. Synthesizing each to accuracy $2^{-\Omega(w)}$ costs $\Or(w)$ gates~\cite{KliuchnikovEtAl2013}. For $\zeta=e^{iz}\operatorname{sgn}(g)\sqrt{|g|}$ on the column side and $\zeta=\sqrt{|g|}$ on the row side, use the unitary completion
\begin{equation}\label{eq:completion}
 R(\zeta)=\begin{pmatrix}\zeta&-\sqrt{1-|\zeta|^2}\\
 \sqrt{1-|\zeta|^2}&\overline{\zeta}\end{pmatrix}.
\end{equation}
It is a real rotation between two equal diagonal phase rotations. Set $\zeta=0$ for invalid slots. This choice makes both columns continuous even at a zero of the sinc factor.

For $a,b\in[0,1]$, $|\sqrt a-\sqrt b|\le\sqrt{|a-b|}$. Evaluating the scalar magnitude to accuracy $\Or(\delta^2)$ therefore suffices for amplitude error $\Or(\delta)$ even near zero and one. A sign error near a zero of $g$ has the same bound, since both candidate success amplitudes are then $\Or(\delta)$. The errors of a direct sum of controlled operations are bounded by the maximum over its labels. For a sequence of gates they add. Using $\Or(\log w)$ additional guard bits for a polynomial number of arithmetic steps and rotations, and a sufficiently large constant in \cref{eq:width}, makes the normalized block error at most $\delta$. No factor $S_\beta$ enters this precision choice.

The assumption on $\ell$ in \cref{sec:cost} imposes no additional restriction on \cref{thm:total}. With the fixed nuclear repulsion accounted for separately, the kinetic energy bound and the Coulomb row sum give $\norm{H_M}\leq C(Nm^2/\ell^2+N^2m/\ell)$ in both models. If $\ell$ exceeds a sufficiently large constant times $N^2mT/\epsilon$, the identity already achieves error at most $T\norm{H_M}\leq\epsilon$. Otherwise $\ell$ is polynomially bounded in $\eta MT/\epsilon$ since $N=\Or(\eta)$ under the charge assumption.

\subsection{Ordered interval preparation and kinetic phases}\label{app:tree}
For each depth and degree, precompute the split probabilities in \cref{eq:split-prep} from the nonnegative recurrence \cref{eq:gamma}. A zero denominator describes an unreachable branch, on which the circuit may act as the identity. In the electronic case the numbers $\alpha_{s_d}$ are rational multiples of $h/(\pi\ell)$ by \cref{eq:entry,eq:slots}. Factoring $(h/(\pi\ell))^k$ out of $\gamma_{d,k}$ leaves dyadic rationals with polynomial bit length in $p,J,w$. Thus the conditional weights can be computed classically to the required accuracy even at high degree.

At each level store up to $p$ records containing the interval address, depth and degree. Controlled by the degree, a record uses at most $\Or(p^2)$ rotations for the multiplexed split. Keep the split decisions and write the children into a new list, retaining degree-one records unchanged. Prefix counts give each nonempty child a destination. A reversible scan over at most $2p$ candidates and $p$ destinations uses $\Or(p^2w)$ gates per level and preserves time order. Retaining the previous lists permits exact reversal of the bookkeeping. Thus preparation and its inverse cost $\Or((J+1)p^3w)$ gates. In particular the circuit never loops over $2^J$ finest cells.

For an interval starting at $a$, compute $\sum_i|k_i|^2$ into a clean register, multiply by $a\kappa^2/2$, apply the resulting phase and reverse the arithmetic. This costs $\Or(\eta w^2)$ gates, including the phase rotation. The depth selects the length in \cref{eq:shift}. Unused factors act as the identity. A reflection about zero on the signal ancillas costs linearly many elementary gates in their number. 
For the full simulation, bound the error of each shifted block by $\epsilon/(C Lp(J+1))$ and that of each elementary split rotation by $\epsilon/(C L(J+1)p^3)$, with $C$ sufficiently large. Use the same latter tolerance for degree preparation and the final kinetic phase of each step. Here the errors refer to the implemented unitaries on clean work registers, using \cref{eq:completion} for the rotations. Arithmetic is reversed exactly with the same rounded data. 
Telescoping over the gates, including the three calls in OAA, costs at most $\epsilon/2$ in vector norm. These tolerances require $w=\Or(\log(\eta MT/\epsilon))$ bits, including guard bits.

\subsection{Interaction coefficients, fixed nuclei, and nuclear motion}\label{sec:inputs}
For equal masses and general real coefficients, the pair amplitudes in \cref{eq:factorP} become $\sqrt{|c_{ij}|/W}$. A direct table for unrelated $c_{ij}$ can be prepared with $\Or(\eta^2 w)$ gates, and a sign table can be accessed within the same bound. The factor $\Or(\eta)$ up to logarithms per integral block in the electronic case uses the structure of the couplings.

For fixed nuclei add the electron-nucleus labels $(i,\kappa')$ with charge $Z_{\kappa'}$ and position $R_{\kappa'}$. Only $k_i$ changes. Different nuclei can connect the same endpoints, so we label their contributions separately before summing. The coefficient in \cref{eq:transfer} becomes $-Z_{\kappa'}e^{-i\kappa\nu\cdot R_{\kappa'}}/(\pi\ell|\nu|^2)$. In \cref{eq:relative-gap} take $x=k_i$, $y=q_i$ and replace $\kappa^2$ by $\kappa^2/2$. The same estimates follow with
\begin{equation}
 W=\binom{\eta}{2}+\eta\sum_{\kappa'}Z_{\kappa'} .
\end{equation}
Choose the interaction type with probabilities proportional to its total subnormalization. Within the nuclear type, prepare the electron uniformly and the nucleus with amplitudes proportional to $\sqrt{Z_{\kappa'}}$. The known positions can be loaded by a reversible scan in $\Or(N_{\rm nuc}w)$ gates. Since $N_{\rm nuc}\leq\sum_{\kappa'}Z_{\kappa'}=\Or(\eta)$, we still have $W=\Or(\eta^2)$ and the first bound in \cref{eq:finalgate} follows. For a single electron only the electron-nucleus terms are needed. A known scalar energy contributes only a phase.

For coupled electron-nuclear dynamics in \cref{eq:coulomb-full}, the kinetic energy difference for a transfer $\nu$ is
\begin{equation}\label{eq:mass-gap}
    E_q-E_k=\kappa^2 a_{ij}\left(|x+\nu|^2-|x|^2\right),
    \quad a_{ij}=\frac{\mu_i^{-1}+\mu_j^{-1}}{2},
    \quad x=\frac{k_i/\mu_i-k_j/\mu_j}{2a_{ij}}.
\end{equation}
Rounding the inverse masses to $w$ bits perturbs the kinetic energy in operator norm by at most $\Or(N\kappa^2m^2 2^{-w})$. With $w=\Or(\log(NMT/\epsilon))$, we can make this perturbation at most $\epsilon/(4T)$, so that the error in the time evolution is at most $\epsilon/4$. In what follows, we use the rounded inverse masses in \cref{eq:mass-gap}.

The mass bounds give constants $0<a_-\leq a_{ij}\leq a_+$ independent of $N$. Since each component of $x$ and $x+\nu$ lies in $[-m,m]$, we have $|E_q-E_k|\leq 3a_+\kappa^2m^2$. Thus it suffices to take $0\leq u\leq\lceil\log_2\max\{1,3a_+h\kappa^2m^2\}\rceil$. We test bin membership by comparing $|E_q-E_k|/\kappa^2$ with the dyadic thresholds in \cref{app:slot}. For a transfer in bin $u$, \cref{eq:mass-gap} gives
\begin{equation}
    \big||x+\nu|^2-|x|^2\big|\leq \frac{D_u}{a_{ij}}\leq\frac{D_u}{a_-}.
\end{equation}
Using $D_u/a_-$ in \cref{eq:slots,eq:endpoints} gives a common slot count for all pairs. We can choose $a_-$ to be a power of two. The scaled energy difference is dyadic, and each component of $x$ is rational with an $\Or(w)$-bit numerator and denominator. Clearing denominators therefore allows exact bin tests and endpoint rounding by integer comparisons and integer square roots as in \cref{app:slot}. We use the energy difference in \cref{eq:mass-gap} to compute the phase and the sinc factor.

Let $z_i$ denote the charge of particle $i$, so that $c_{ij}=z_i z_j$. We prepare the two particle labels independently, each with amplitudes proportional to $\sqrt{|z_i|}$, and give labels with $i\geq j$ zero success amplitude. Thus each valid pair has weight $|c_{ij}|/(\sum_a|z_a|)^2$, with the sign of $c_{ij}$ included in the phase. This replaces $W$ in \cref{eq:allh} by $(\sum_a|z_a|)^2=(\eta+\sum_{\kappa'}Z_{\kappa'})^2=\Or(N^2)$. Preparing the two labels and loading their masses and charges by a reversible scan costs $\Or(Nw)$ gates.

For both the kinetic conjugations in \cref{eq:shift} and the free evolution in \cref{eq:exact-step}, we compute $\sum_{i=1}^N |k_i|^2/\mu_i$ as in \cref{app:tree}, with one additional multiplication per particle. This costs $\Or(Nw^2)$ gates. With $\lambda=\Or(N^2m/\ell)$ and simulation tolerance $\epsilon/2$ for the rounded Hamiltonian, \cref{eq:choice} gives $J,p=\Or(w)$ and $L=\Or(TN^4w)$. Substituting into \cref{eq:explicitcost} with $N$ in place of $\eta$ gives $\Or(TN^5w^5+TN^4w^6)$ gates, proving the second bound in \cref{eq:finalgate}.

\section{End-to-end comparison with prior state-of-the-arts}\label{sec:app_end_to_end_compare}

We compare our algorithm with prior first-quantized quantum algorithms for both Hamiltonian simulation and ground-state energy estimation. To make the comparison under the same spatial accuracy requirements, we use the spatial discretization estimates of Fang and Zhang~\cite{FangZhang2026} throughout, as they explicitly track the dependence on the system size $\eta$. 

Recall that $M^{1/3}\asymp\ell\Lambda_m$. When accounting for the spatial errors, we restore the volume dependence in the gate counts of prior algorithms, where the polynomial dependence on $M^{1/3}$ at fixed volume arises from the physical momentum cutoff $M^{1/3}/\ell\asymp\Lambda_m$. By~\cite[Corollaries~17 and~19]{FangZhang2026}, it suffices to take
\begin{equation}
\Lambda_m=
\begin{cases}
\Or(T^{1/2}\eta^3\epsilon^{-3/4}) & \text{for dynamics},\\[4pt]
\Or(\eta^{9/4}\epsilon^{-1/3}) & \text{for ground-state energy estimation}.
\end{cases}
\end{equation}
Substituting these choices into the corresponding gate counts gives the end-to-end complexities in \cref{tab:all-compare}.

At first sight, the exponential improvement in basis-size dependence appears to come at the expense of a less favorable dependence on the number of electrons. However, once the basis size and computational domain are chosen to achieve a prescribed accuracy for the continuum problem, our algorithm improves upon existing interaction-picture bounds in both the system size and the target precision, as shown in \cref{tab:all-compare}.

We emphasize that the improvement in precision dependence is robust to sharper spatial discretization estimates. For ground-state energy estimation, the $\Or(M^{-1})$ basis-set convergence rate~\cite{FangZhang2026,BerryTikkuSimonBabbush2026} is sharp in general for plane-wave discretizations~\cite{FangZhang2026}. Thus, even at fixed volume, $M=\Omega(\epsilon^{-1})$ may be necessary. Even with the nearly optimal basis size $M=\widetilde{\Or}(\epsilon^{-1})$ achieved under stronger localization assumptions~\cite{BerryTikkuSimonBabbush2026}, the standard interaction-picture gate bound would still scale as $\widetilde{\Or}(\epsilon^{-4/3})$. Our algorithm already achieves $\widetilde{\Or}(\epsilon^{-1})$ under the assumptions of~\cite{FangZhang2026}.

\begin{table*}[htbp]
\centering
\small
\setlength{\tabcolsep}{5pt}
\resizebox{\linewidth}{!}{%
\begin{tabular}{@{}lcc@{}}
\hline\hline
Algorithm & Gate count with basis size $M$ & End-to-end gate count \\
\hline
\multicolumn{3}{c}{\textbf{(a) Hamiltonian simulation}} \\
\hline
Qubitization~\cite{LowChuang2019,SuBerryWiebeRubinBabbush2021}
& $\widetilde{\Or}\left(T(\eta^2M^{2/3}+\eta^3M^{1/3})\polylog(1/\epsilon)\right)$
& $\widetilde{\Or}\left(T^2\eta^8\epsilon^{-3/2}\right)$ \\[5pt]
Interaction picture~\cite{BabbushBerryMcCleanNeven2019,SuBerryWiebeRubinBabbush2021}
& $\widetilde{\Or}\left(T\eta^3M^{1/3}\polylog(1/\epsilon)\right)$
& $\widetilde{\Or}\left(T^{3/2}\eta^6\epsilon^{-3/4}\right)$ \\[5pt]
\textbf{This work}
& {\boldmath $\widetilde{\Or}\left(T\eta^5\polylog(M/\epsilon)\right)$}
& {\boldmath $\widetilde{\Or}\left(T\eta^5\polylog(1/\epsilon)\right)$} \\[2pt]
\hline
\multicolumn{3}{c}{\textbf{(b) Ground-state energy estimation}} \\
\hline
Qubitization~\cite{LowChuang2019,SuBerryWiebeRubinBabbush2021}
& $\widetilde{\Or}\left((\eta^2M^{2/3}+\eta^3M^{1/3})/\epsilon\right)$
& $\widetilde{\Or}\left(\eta^{6.5}\epsilon^{-5/3}\right)$ \\[5pt]
SOS spectral amplification~\cite{DutkiewiczWhiteLowDePrinceHarriganEtAl2026}
& $\widetilde{\Or}\left((\eta^2M^{1/2}+\eta^{5/2}M^{1/3})/\epsilon\right)$
& $\widetilde{\Or}\left(\eta^{5.375}\epsilon^{-3/2}\right)$ \\[5pt]
Interaction picture~\cite{BabbushBerryMcCleanNeven2019,SuBerryWiebeRubinBabbush2021}
& $\widetilde{\Or}\left(\eta^3M^{1/3}/\epsilon\right)$
& $\widetilde{\Or}\left(\eta^{5.25}\epsilon^{-4/3}\right)$ \\[5pt]
\textbf{This work}
& {\boldmath $\widetilde{\Or}\left(\eta^5\epsilon^{-1}\polylog(M)\right)$}
& {\boldmath $\widetilde{\Or}\left(\eta^5\epsilon^{-1}\right)$} \\[2pt]
\hline\hline
\end{tabular}%
}
\caption{Gate complexity of first-quantized quantum algorithms for neutral molecules with $\eta$ electrons and fixed nuclei. Here $M$ denotes the number of one-particle plane waves, $T\geq 1$ is the evolution time, and $\epsilon$ is the target accuracy. The middle column gives the gate counts at fixed volume. For all algorithms, the last column uses the spatial parameters of Fang and Zhang~\cite[Corollaries~17 and~19]{FangZhang2026} to control both finite-domain and basis-set errors. These choices allow a direct comparison of the dependence on $\eta$, which remains partly implicit in the corresponding bounds of Berry et al.~\cite{BerryTikkuSimonBabbush2026}. The SOS bounds also assume the scaling conditions in~\cite[Sec.~III]{DutkiewiczWhiteLowDePrinceHarriganEtAl2026}. Both tasks assume a prepared input state. For ground-state energy estimation, we assume constant ground-state overlap and constant success probability. Here $\widetilde{\Or}(g)=\Or(g\,\polylog(g))$.}
\label{tab:all-compare}
\end{table*}

\end{document}